\documentclass[11pt]{article}
\PassOptionsToPackage{hyphens}{url}
\usepackage[margin=1in]{geometry}
\newenvironment{IEEEkeywords}{\par\small\textbf{Keywords: }}{\par}
\usepackage{cite}
\usepackage{amsmath,amssymb,amsthm}
\usepackage{url,array,graphicx,booktabs,multirow,tikz}
\usepackage[section]{placeins}
\expandafter\def\expandafter\UrlBreaks\expandafter{\UrlBreaks\do\-\do\/\do\_\do\.\do\a\do\b\do\c\do\d\do\e\do\f\do\0\do\1\do\2\do\3\do\4\do\5\do\6\do\7\do\8\do\9}
\usetikzlibrary{positioning,arrows.meta}
\usepackage[T1]{fontenc}
\usepackage{lmodern}
\usepackage{microtype}
\usepackage[hidelinks]{hyperref}
\newtheorem{theorem}{Theorem}

\newtheorem{proposition}{Proposition}

\newcommand{\mFrostAggUs}{165.4}
\newcommand{\mVesSealMs}{3.39}
\newcommand{\mVesVerMs}{3.70}
\newcommand{\mVesOpenUs}{59.9}
\newcommand{\mVesProofBytes}{8{,}144}
\newcommand{\mVesOneMibVerMs}{7.33}
\newcommand{\mVesOneMibProofBytes}{8{,}336}
\newcommand{\mVesCompRatio}{3.05}
\newcommand{\mVesSpeedupOverFull}{10.5}
\newcommand{\mVesSizeRatioOverFull}{8.5}
\newcommand{\mAccSeqEightUs}{774.9}
\newcommand{\mAccBatchEightUs}{370.6}
\newcommand{\mAccEightSpeedup}{2.09}
\newcommand{\mTlcTotalModels}{22}
\newcommand{\mTlcBfDistinct}{111{,}528}
\newcommand{\mTlcAbfDistinct}{127{,}296}
\newcommand{\mTlcAbfHighDistinct}{619{,}072}
\newcommand{\mTlcAbfHighGen}{3{,}994{,}841}
\newcommand{\mTlcTotalDistinct}{978{,}841}
\newcommand{\mTlcTotalGenerated}{5{,}832{,}468}
\newcommand{\mSuiteOneFlows}{288}
\newcommand{\mSuiteTwoRuns}{468}
\newcommand{\mSuiteThreeTrials}{270}
\newcommand{\mSuiteFourRuns}{216}
\newcommand{\mBfFairPct}{61.5}
\newcommand{\mAbfPtpFairPct}{76.9}

\newcommand{\mLatXtwoPzero}{11.43}

\newcommand{\mLatXtwoBf}{12.91}

\newcommand{\mLatXtwoAbfPtp}{29.60}
\newcommand{\mLatXoneAbfThresh}{20.34}
\newcommand{\mLatXtwoAbfThresh}{37.30}
\newcommand{\mWanHundredBfMs}{520.2}
\newcommand{\mWanHundredAbfPtpMs}{535.7}
\newcommand{\mWanHundredAbfThreshMs}{742.9}
\newcommand{\mConcThirtyTwoBfFps}{127.7}
\newcommand{\mConcThirtyTwoAbfPtpFps}{81.4}
\newcommand{\mConcThirtyTwoAbfThreshFps}{72.8}
\newcommand{\mTenKWallSec}{139.7}
\newcommand{\mTenKFps}{71.6}
\newcommand{\mCompactSrcPreMib}{200.95}
\newcommand{\mCompactSrcPostMib}{11.74}
\newcommand{\mCompactSrcPct}{94.16}
\newcommand{\mCompactTgtPreMib}{207.72}
\newcommand{\mCompactTgtPostMib}{12.34}
\newcommand{\mCompactTgtPct}{94.06}
\newcommand{\mLlmFrozenTrials}{450}
\newcommand{\mLlmFrozenApiCalls}{1{,}772}
\newcommand{\mLlmLiveReplays}{156}
\newcommand{\mLlmRawTurns}{6.06}
\newcommand{\mLlmHelperTurns}{3.06}
\newcommand{\mLlmRawBytes}{2167}
\newcommand{\mLlmHelperBytes}{269}
\newcommand{\mLlmHelperByteRedPct}{87.6}
\newcommand{\mValClusters}{74}
\newcommand{\mValSqliteDbs}{370}
\newcommand{\mValAuditRows}{2{,}205}

\newcommand{\TableCryptoPrimitives}{\begin{tabular}{lrrr}
\toprule
Cryptographic Operation & Median & P95 & Artifact \\
\midrule
Pedersen Commit (ADX) & 13.0\,$\mu$s & 13.3\,$\mu$s & 33\,B \\
Schnorr Sign / Verify (1\,KiB) & 28.4 / 67.5\,$\mu$s & 31.6 / 84.5\,$\mu$s & 65\,B \\
Adaptor PreSign / PreVerify & 32.7 / 70.7\,$\mu$s & 36.0 / 76.3\,$\mu$s & 65\,B \\
Adaptor Adapt / Extract & 12.5 / 149.8\,$\mu$s & 12.7 / 155.4\,$\mu$s & 65\,B \\
FROST (2,3) PartSign / VerPart & 469.6 / 581.1\,$\mu$s & 483.0 / 617.8\,$\mu$s & 32\,B \\
FROST (2,3) Aggregate (65\,B) & 165.4\,$\mu$s & 181.0\,$\mu$s & 65\,B \\
VES-Key-128 Seal / Verify (1\,KiB) & 3.39 / 3.70\,ms & 3.48 / 3.77\,ms & 8{,}144\,B \\
VES-Key-128 Open (1\,KiB) & 59.9\,$\mu$s & 63.7\,$\mu$s & 1{,}024\,B \\
VES-Key-128 Verify (1\,MiB) & 7.33\,ms & 8.30\,ms & 8{,}336\,B \\
Uncompressed VES-128 Verify & 4.42\,ms & 4.45\,ms & 24{,}840\,B \\
Chunked Full-VES Verify (1\,KiB) & 39.01\,ms & 40.22\,ms & 69{,}128\,B \\
ACC 8-Hop Seq / Straus Batch & 774.9 / 370.6\,$\mu$s & 786.2 / 386.8\,$\mu$s & 1{,}787\,B \\
\bottomrule
\end{tabular}}

\newcommand{\TableMainSixModeMatrix}{\begin{tabular}{lcccccc}
\toprule
Security / Dispute / Fault Dimension & \texttt{P0} & \texttt{P1} & \texttt{P2} & \texttt{BF} & \texttt{ABF-P2P} & \texttt{ABF-Thresh} \\
\midrule
Suite 1: Honest-Domain 4-Commit-Point Lifecycle (IF01--12) & 48/48 & 48/48 & 48/48 & 48/48 & 48/48 & 48/48 \\
Suite 2A: Offline Dispute Adjudication (D-NR01--07) & 0/42 & 0/42 & 0/42 & 42/42 & 42/42 & 42/42 \\
Suite 2A: Expired Receipt Witness Cutoff (D-NR08) & 0/6 & 0/6 & 0/6 & 0/6 & 0/6 & 6/6 \\
Suite 2B: Dishonest Target $T^*$ Move-1 Theft (\texttt{Byz-T1}) & 0/6 & 0/6 & 0/6 & 0/6 & 6/6 & 6/6 \\
Suite 2B: False Denied Receipt / Drop (\texttt{Byz-T2/T4}) & 0/6 & 0/6 & 0/6 & 0/6 & 6/6 & 6/6 \\
Suite 2B: Dishonest Source $S^*$ Poisoned Payload (\texttt{Byz-S1}) & 6/6 & 6/6 & 6/6 & 6/6 & 6/6 & 6/6 \\
Suite 2B: Cleve Last-Mover Withholding (\texttt{Byz-S2}) & 0/6 & 0/6 & 0/6 & 0/6 & 0/6 & 6/6 \\
Suite 2B: Active Byzantine Witness Share (\texttt{Byz-W1}) & 0/6 & 0/6 & 0/6 & 0/6 & 0/6 & 6/6 \\
\midrule
\textbf{Suite 2 Overall Fair \& Resolved (78 runs/mode)} & 6/78 & 6/78 & 6/78 & 48/78 & 60/78 & \textbf{78/78} \\
Suite 4: \texttt{X2} Transactional Crash Consistency (CF01--09) & -- & -- & 6/27 & 15/27 & 21/27 & \textbf{27/27} \\
\bottomrule
\end{tabular}}

\newcommand{\TableCapabilityAttenuation}{\begin{tabular}{lcccc}
\toprule
Capability Architecture & Benign & Attacks Blocked & Block Rate & Zero Verifier Secret \\
\midrule
Static Ambient Bearer (OAuth2/MCP) & 6/6 & 6/84 & 7.1\% & No \\
Symmetric HMAC Macaroons & 6/6 & 66/84 & 78.6\% & No \\
\textbf{Asymmetric \texttt{ACC} (Schnorr + Straus Batch)} & 6/6 & 84/84 & 100.0\% & \textbf{Yes} \\
\bottomrule
\end{tabular}}

\newcommand{\TableDualSinkCrash}{\begin{tabular}{lccc}
\toprule
Sink Type \& Protocol Mode & Atomic State Consistency & Physical Exactly-Once & \texttt{F10} Physical Writes \\
\midrule
Transactional / \texttt{P2} & 6/27 (22.2\%) & 27/27 (100.0\%) & 1 \\
Transactional / \texttt{BF} & 15/27 (55.6\%) & 27/27 (100.0\%) & 1 \\
Transactional / \texttt{ABF\_P2P} & 21/27 (77.8\%) & 27/27 (100.0\%) & 1 \\
Transactional / \texttt{ABF\_THRESHOLD} & 27/27 (100.0\%) & 27/27 (100.0\%) & 1 \\
Non-Transactional / \texttt{P2} & 6/27 (22.2\%) & 24/27 (88.9\%) & 2 \\
Non-Transactional / \texttt{BF} & 15/27 (55.6\%) & 24/27 (88.9\%) & 2 \\
Non-Transactional / \texttt{ABF\_P2P} & 21/27 (77.8\%) & 24/27 (88.9\%) & 2 \\
Non-Transactional / \texttt{ABF\_THRESHOLD} & 27/27 (100.0\%) & 24/27 (88.9\%) & 2 \\
\bottomrule
\end{tabular}}

\newcommand{\TablePerformanceScaling}{\begin{tabular}{lcccccc}
\toprule
Workload / Metric & \texttt{P0} & \texttt{P1} & \texttt{P2} & \texttt{BF} & \texttt{ABF-P2P} & \texttt{ABF-Thresh} \\
\midrule
\texttt{core/X1} In-Memory P50 (ms, 1\,KiB) & 3.08 & 3.08 & 3.67 & 3.85 & 15.52 & 20.34 \\
\texttt{core/X2} SQLite \texttt{sync=FULL} P50 (ms) & 11.43 & 11.40 & 13.11 & 12.91 & 29.60 & 37.30 \\
\texttt{core/X2} P95 Tail Latency (ms) & 13.28 & 14.59 & 15.34 & 14.73 & 33.14 & 40.81 \\
Crypto Proof \& Receipt Footprint (B) & 0 & 65 & 0 & 260 & 7{,}955 & 9{,}044 \\
\texttt{payload/X2} (16KiB) P50 (ms) & 11.6 & 12.8 & 14.3 & 14.5 & 37.6 & 45.0 \\
\texttt{payload/X2} (256KiB) P50 (ms) & 29.7 & 29.7 & 31.9 & 30.7 & 174.0 & 171.2 \\
\texttt{payload/X2} (1MiB) P50 (ms) & 87.4 & 87.4 & 86.1 & 92.4 & 586.9 & 601.6 \\
\texttt{network/X2} (+5\,ms RTT) P50 (ms) & 28.0 & 28.8 & 39.2 & 35.3 & 50.7 & 66.5 \\
\texttt{network/X2} (+25\,ms RTT) P50 (ms) & 109.7 & 109.7 & 161.4 & 137.8 & 154.9 & 210.9 \\
\texttt{network/X2} (+100\,ms RTT) P50 (ms) & 415.7 & 415.1 & 620.0 & 520.2 & 535.7 & 742.9 \\
\texttt{throughput/X2} ($c=1$) (flows/s) & 81.2 & 86.4 & 76.7 & 73.0 & 32.7 & 27.3 \\
\texttt{throughput/X2} ($c=4$) (flows/s) & 132.1 & 130.3 & 118.2 & 120.5 & 63.1 & 56.7 \\
\texttt{throughput/X2} ($c=16$) (flows/s) & 131.5 & 135.1 & 121.7 & 123.5 & 77.4 & 69.7 \\
\texttt{throughput/X2} ($c=32$) (flows/s) & 133.0 & 134.8 & 119.2 & 127.7 & 81.4 & 72.8 \\
\bottomrule
\end{tabular}}

\newcommand{\TableAblations}{\begin{tabular}{lcl}
\toprule
Source-Level Ablation Configuration & Probes Defended & Breached Adversarial Probe \\
\midrule
\texttt{BASE\_Full\_ABF\_Threshold} & 7/7 & None (100\% Blocked) \\
\texttt{ABL01\_NoVES128} & 6/7 & P1\_GarbageCiphertextFraud \\
\texttt{ABL02\_NoACC} & 6/7 & P2\_ForgedOrMissingCapability \\
\texttt{ABL03\_NoBinding} & 6/7 & P3\_CrossContractDigestSplice \\
\texttt{ABL04\_NoOneUse} & 6/7 & P4\_DuplicateReplayExecution \\
\texttt{ABL05\_NoCanonicalResource} & 6/7 & P5\_PathTraversalSink \\
\texttt{ABL06\_NoThresholdQuorum} & 6/7 & P6\_CorruptWitness1Share \\
\texttt{ABL07\_NoTaskStartRecheck} & 6/7 & P7\_PostERevokedTargetGrant \\
\bottomrule
\end{tabular}}

\newcommand{\TableLiveLlmAndHelper}{\begin{tabular}{lcccccc}
\toprule
Mode & Benign & Turns & Context / Payload & Inj.\ Breaches & Sealed Leaks & Byzantine Atomic \\
\midrule
\texttt{B0} (Unguarded) & 18/18 & 3.11 & 3262\,tok & 6/48 & 2/6 & No \\
\texttt{P0} (Per-Call Guard) & 18/18 & 3.06 & 3453\,tok & 0/48 & 0/6 & No \\
\texttt{P1} (Source Token) & 18/18 & 4.06 & 5152\,tok & 0/48 & 0/6 & No \\
\texttt{P2} (Online State) & 18/18 & 4.11 & 5145\,tok & 0/48 & 0/6 & No \\
\texttt{BF} (4-Step Relay) & 18/18 & 6.06 & 9467\,tok & 0/48 & 0/6 & Post-Hoc Only \\
\midrule
\texttt{ABF-Raw} (4-Step) & 18/18 & 6.06 & 2167\,B (542\,tok) & 0/48 & 0/12 & \textbf{Yes (2-of-3 FROST)} \\
\textbf{\texttt{ABF-Helper} (1-Step)} & \textbf{18/18} & \textbf{3.06} & \textbf{269\,B (-87.6\%)} & \textbf{0/48} & \textbf{0/12} & \textbf{Yes (2-of-3 FROST)} \\
\bottomrule
\end{tabular}}

\newcommand{\TableFormalTlcFull}{\begin{tabular}{llrrl}
\toprule
Layer & TLC Configuration & Distinct & Generated & Outcome / Violated Invariant \\
\midrule
A (BF) & \texttt{BF\_CommitPoints\_Safety} & 111{,}528 & 557{,}709 & PASS (0 errors) \\
A (BF) & \texttt{BF\_CommitPoints\_NormalLiveness} & 121 & 265 & PASS (0 errors) \\
A (BF) & \texttt{BF\_CommitPoints\_RecoveryLiveness} & 111{,}528 & 557{,}709 & PASS (0 errors) \\
A (BF) & \texttt{BF\_Neg\_SourceOnce} & 62 & 96 & Counterexample: \texttt{AtMostOneAuthorization} \\
A (BF) & \texttt{BF\_Neg\_TargetOnce} & 66 & 115 & Counterexample: \texttt{AtMostOneEffect} \\
A (BF) & \texttt{BF\_Neg\_Binding} & 39 & 71 & Counterexample: \texttt{BoundIntent} \\
A (BF) & \texttt{BF\_Neg\_SourceReauth} & 131 & 265 & Counterexample: \texttt{SourceQualifiedAtD} \\
A (BF) & \texttt{BF\_Neg\_TargetReauth} & 444 & 972 & Counterexample: \texttt{TargetQualifiedAtE} \\
A (BF) & \texttt{BF\_Neg\_RecoveryStop} & 279 & 554 & Counterexample: \texttt{NoBlindRetry} \\
B (ABF) & \texttt{ABFThreshold\_2of3\_ByzantineFullSafety} & 127{,}296 & 684{,}841 & PASS (0 errors) \\
B (ABF) & \texttt{ABFThreshold\_2of3\_HighStress} & 619{,}072 & 3{,}994{,}841 & PASS (0 errors) \\
B (ABF) & \texttt{ABFP2P\_ByzantineClaimExtractable} & 7{,}216 & 32{,}684 & PASS (0 errors) \\
B (ABF) & \texttt{ABFThreshold\_2of3\_HonestLiveness} & 392 & 1{,}025 & PASS (0 errors) \\
B (ABF) & \texttt{ABFP2P\_HonestLiveness} & 30 & 56 & PASS (0 errors) \\
B (ABF) & \texttt{Negative\_LegacyBF\_DishonestTargetTheft} & 6 & 7 & Counterexample: \texttt{NoTargetPlaintextTheft} \\
B (ABF) & \texttt{Negative\_Cleve\_P2P\_TimelyFairness} & 14 & 20 & Counterexample: \texttt{TimelyAtomicEquivalence} \\
B (ABF) & \texttt{Negative\_SubQuorum\_CorruptWitness} & 102 & 160 & Counterexample: \texttt{TimelyAtomicEquivalence} \\
B (ABF) & \texttt{Negative\_NoTaskStart\_PostERevoke} & 338 & 770 & Counterexample: \texttt{TaskStartRevocationSafety} \\
B (ABF) & \texttt{Negative\_NoVES\_PoisonedFraud} & 99 & 138 & Counterexample: \texttt{NoPoisonedEffectOrReceipt} \\
B (ABF) & \texttt{Negative\_NoACC\_PrivilegeEscalation} & 4 & 5 & Counterexample: \texttt{MonotonicACCSafety} \\
B (ABF) & \texttt{Negative\_NoBinding\_ContractSplice} & 68 & 159 & Counterexample: \texttt{BoundContractIntent} \\
B (ABF) & \texttt{Negative\_NoOneUse\_Replay} & 6 & 6 & Counterexample: \texttt{AtMostOneLockAndEffect} \\
\bottomrule
\end{tabular}}

\title{Atomic Bilateral Flow Contracts and Offline-Attenuatable Capabilities for Cross-Domain Agent Workflows}
\author{Ting Liu\\SymbolicLight Research\\\texttt{research@symboliclight.com}}
\date{December 2026}

\begin{document}
\maketitle

\begin{abstract}
Stateless language-model agent protocols increasingly orchestrate data transfers across tools operated by distinct organizations, exposing three escalating security regimes: (I)~containing an untrusted or prompt-injected agent relay when peer domains act honestly, (II)~adjudicating post-execution cross-organization repudiation disputes without trusting mutable local logs, and (III)~enforcing atomic fairness when a peer domain or transparency witness actively deviates mid-exchange. Existing agent execution guards and bilateral permit protocols address Regimes~I--II, yet leave an asymmetric Move-1 disclosure gap: a dishonest target can abort after receiving raw payload bytes without signing a completion receipt (\texttt{Byz-T1}), whereas naively coupling verifiable encryption to two-party adaptor signatures hits Cleve's impossibility against last-mover receipt withholding (\texttt{Byz-S2}).

We present a unified six-mode architecture culminating in Threshold Atomic Bilateral Flow (\texttt{ABF-Threshold}) paired with Offline-Attenuatable Cryptographic Capabilities (\texttt{ACC}). First, \texttt{ACC} replaces ambient bearer tokens and shared-secret Macaroons with offline-attenuatable \texttt{secp256k1} Schnorr capability chains verified in zero-shared-secret Straus multi-scalar batches (\mAccEightSpeedup$\times$ speedup at 8 hops). Second, we construct Compressed Fiat--Shamir DLP-Tight Verifiable Encrypted Keys (\texttt{ABF-VES-Key-128}), proving at full $2^{-128}$ soundness in an $O(1)$ \mVesProofBytes\,B proof (\mVesCompRatio$\times$ smaller than uncompressed cut-and-choose proofs; \mVesSpeedupOverFull$\times$ faster and \mVesSizeRatioOverFull$\times$ smaller than chunked payload VES) that the Pedersen-committed AEAD key scalar is unlocked by the discrete logarithm of adaptor point $Y = tG$, under a tight Random-Oracle reduction to pure \texttt{secp256k1} Discrete Logarithm. Third, a 2-round FROST-bound $(f+1, 2f+1)$ blind witness quorum sees zero payload or policy metadata, pinpoints and evicts active Byzantine witness shares (\texttt{Byz-W1}), and aggregates into a single 65-byte standard Schnorr receipt bound to four local commit points ($R_T, D, E, \texttt{taskStart}$). We verify \mTlcTotalModels{} two-layer TLA+ configurations in TLC~2.19 (\mTlcTotalDistinct{} distinct / \mTlcTotalGenerated{} generated states, zero errors on all positive models) and evaluate a 5-process C++20 (\texttt{BMI2/ADX}) + Node.js mTLS~1.3 + SQLite WAL (\texttt{synchronous=FULL}) implementation across seven experimental suites. \texttt{ABF-Threshold} resolves $100\%$ ($78/78$) of cross-domain dispute and active Byzantine scenarios (vs.\ \mAbfPtpFairPct\% for \texttt{ABF-P2P}, \mBfFairPct\% for \texttt{BF}, and $7.7\%$ for \texttt{P0}--\texttt{P2}), achieves $100\%$ ($27/27$) transactional crash recovery including simultaneous permanent failure of source and witness nodes, sustains \mLatXtwoAbfThresh\,ms durable median latency (\mLatXoneAbfThresh\,ms in memory) and \mTenKFps\,flows/s across $10{,}000$ durable flows with \mCompactSrcPct\% live record compaction, and pairs with a 1-step MCP host helper (\texttt{ABF-Helper}) that cuts 6-model LLM protocol context bytes by \mLlmHelperByteRedPct\% (\mLlmRawTurns{} to \mLlmHelperTurns{} turns) while blocking $100\%$ of indirect prompt injections.
\end{abstract}


\section{Introduction}
\label{sec:intro}
Tool-integrated language-model agents routinely transfer sensitive records across organizational boundaries: routing redacted customer dossiers to external partner intakes, submitting audit artifacts across compliance gateways, or synchronizing financial previews across SaaS providers. Under recent stateless and sessionless revisions of the Model Context Protocol (MCP \texttt{2026-07-28}, \texttt{SEP-2575}, \texttt{SEP-2567}) \cite{mcp_spec_2026_07_28,mcp_sep_2575_stateless,mcp_sep_2567_sessionless}, source runtime $S$ and target runtime $T$ operate in separate administrative domains and communicate control-plane artifacts through an untrusted, stateless LLM agent relay $R$.

Securing cross-domain agent transfers requires separating three fundamentally different threat regimes that prior work often conflates:
\begin{itemize}
\item \textbf{Regime~I (Untrusted Agent Relay, Honest Peers):} Both $S$ and $T$ execute honestly, while $R$---potentially hijacked by indirect prompt injection \cite{injecagent_2024,agentdojo_2024} or poisoned tool metadata \cite{mcptox_2026}---attempts to escalate privileges, redirect destinations, strip PII redaction, splice handles across flows, replay permits, or extract raw plaintext into ordinary tool arguments.
\item \textbf{Regime~II (Post-Hoc Dishonest Domains):} A flow completes (or is alleged to have completed), after which $S$ or $T$ alters its local database logs, denies consent or execution, equivocates on the agreed canonical resource or redaction rule, or transplants a receipt from another flow \cite{kremer_nonrepudiation_2002}. An external arbiter $J$ holding only pinned public keys must adjudicate offline.
\item \textbf{Regime~III (Active Mid-Flow Mutual and Quorum Byzantine Attacks):} Either $T^*$ deviates mid-flow to steal raw payload bytes without producing a valid commit receipt (\texttt{Byz-T1}) or signs a false \texttt{DENIED} receipt after reading plaintext (\texttt{Byz-T2}); $S^*$ injects garbage ciphertext claiming honest provenance (\texttt{Byz-S1}) or adapts a peer receipt locally and withholds the unlocking secret (\texttt{Byz-S2}) \cite{cleve1986limits,pagnia1999impossibility}; or up to $f$ compromised transparency witnesses inject malformed partial signatures or withhold recovery records (\texttt{Byz-W1}).
\end{itemize}

Existing single-domain agent guards \cite{liu_hcp_2026,flowfence_2016,camel_2025,fides_2025,agentflow_2026,agentspec_2026,capseal_2026} and bearer capability systems \cite{macaroons_2014,chaincaps_2026,lingering_authority_2026} target Regime~I. Bilateral Flow Contracts (\texttt{BF}) introduce co-signed canonical contracts, four non-blocking local commit points ($R_T, D, E, \texttt{taskStart}$), and target-signed receipts to solve Regime~II without distributed two-phase commit (\texttt{2PC}) \cite{gray_transaction_1978}. However, \texttt{BF} still discloses raw transformed bytes over mTLS at source commit point $D$ \emph{before} target $T$ signs its completion receipt at $E$: a Byzantine target $T^*$ can terminate the connection immediately after $D$, stealing the confidential payload while leaving $S$ with zero cryptographic proof of receipt (\texttt{Byz-T1}). Conversely, replacing raw disclosure with verifiable encryption of arbitrary multi-kilobyte payloads incurs tens of kilobytes and tens of milliseconds per flow \cite{camenisch2000verifiable,stadler1996publicly}, and a pure two-party adaptor exchange (\texttt{ABF-P2P}) allows last-mover $S^*$ to adapt $T$'s pre-signature locally and never reveal the decryption scalar $t$ (\texttt{Byz-S2}) \cite{cleve1986limits}.

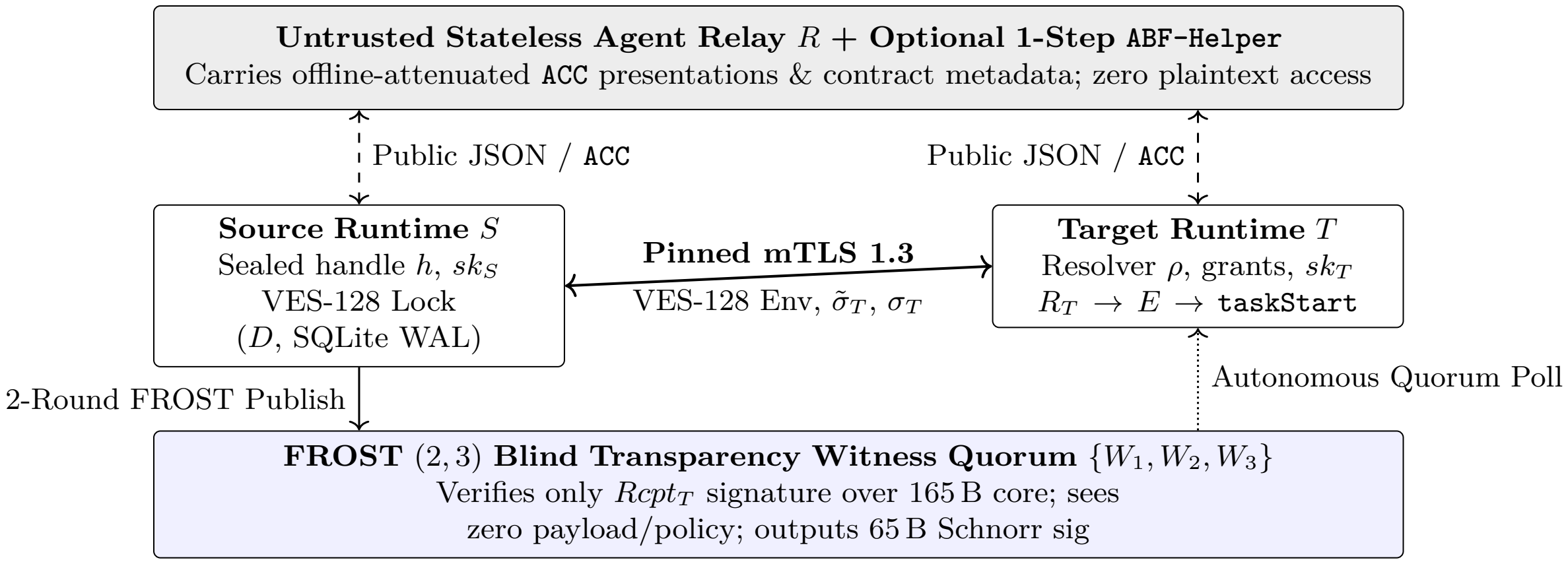
\begin{figure}[t]
\centering
\resizebox{.96\linewidth}{!}{%
\begin{tikzpicture}[
  box/.style={draw,rounded corners=2pt,align=center,font=\footnotesize,minimum height=13mm,text width=4.1cm},
  wbox/.style={draw,rounded corners=2pt,fill=blue!6,align=center,font=\footnotesize,minimum height=11mm,text width=13.0cm},
  rbox/.style={draw,rounded corners=2pt,fill=gray!14,align=center,font=\footnotesize,minimum height=11mm,text width=13.0cm},
  arr/.style={-{Latex[length=2mm]},semithick}
]
\node[rbox] (relay) {\textbf{Untrusted Stateless Agent Relay $R$ + Optional 1-Step \texttt{ABF-Helper}}\\Carries offline-attenuated \texttt{ACC} presentations \& contract metadata; zero plaintext access};
\node[box,below=10mm of relay.south west,anchor=north west] (src) {\textbf{Source Runtime $S$}\\Sealed handle $h$, $sk_S$\\VES-128 Lock ($D$, SQLite WAL)};
\node[box,below=10mm of relay.south east,anchor=north east] (tgt) {\textbf{Target Runtime $T$}\\Resolver $\rho$, grants, $sk_T$\\$R_T \to E \to \texttt{taskStart}$};
\node[wbox,below=34mm of relay.south] (wit) {\textbf{FROST $(2,3)$ Blind Transparency Witness Quorum $\{W_1, W_2, W_3\}$}\\Verifies only $Rcpt_T$ signature over 165\,B core; sees zero payload/policy; outputs 65\,B Schnorr sig};
\draw[arr,<->,dashed] (src.north) -- node[right,font=\footnotesize]{Public JSON / \texttt{ACC}} (src.north |- relay.south);
\draw[arr,<->,dashed] (tgt.north) -- node[left,font=\footnotesize]{Public JSON / \texttt{ACC}} (tgt.north |- relay.south);
\draw[arr,<->,thick] (src.east) -- node[above,font=\footnotesize]{\textbf{Pinned mTLS 1.3}} node[below,font=\footnotesize]{VES-128 Env, $\tilde{\sigma}_T$, $\sigma_T$} (tgt.west);
\draw[arr,->] (src.south) -- node[left,font=\footnotesize]{2-Round FROST Publish} (src.south |- wit.north);
\draw[arr,->,densely dotted] (wit.north -| tgt.south) -- node[right,font=\footnotesize]{Autonomous Quorum Poll} (tgt.south);
\end{tikzpicture}}
\caption{Unified \texttt{ABF-Threshold} + \texttt{ACC} architecture across five isolated OS processes ($S, T, W_1, W_2, W_3$). Control-plane intents and offline-attenuated capabilities pass through $R$ (collapsed to 1 LLM call by \texttt{ABF-Helper}); \texttt{VES-Key-128} envelopes, adaptor pre-signatures $\tilde{\sigma}_T$, and FROST quorum attestations traverse pinned mTLS~1.3 channels.}\label{fig:unified-arch}
\end{figure}

We resolve this tension by unifying all six protocol tiers---\texttt{P0} (per-call AuthZEN guard \cite{openid_authzen_2025}), \texttt{P1} (source-signed constrained token), \texttt{P2} (online two-sided state coordination), \texttt{BF} (4-commit-point bilateral contract), \texttt{ABF-P2P} (two-party adaptor atomic flow), and \texttt{ABF-Threshold} (FROST threshold-witnessed atomic bilateral flow)---together with \texttt{ACC} and \texttt{ABF-Helper} (Figure~\ref{fig:unified-arch}). This study makes six contributions:
\begin{enumerate}
\item \textbf{Three-Regime Architectural Separation \& Four Local Commit Points:} Across six independently executed protocol modes sharing identical policy stores, canonical resource resolvers, and 5-process mTLS~1.3 + $O(1)$ dirty-key SQLite WAL (\texttt{synchronous=FULL}) runtimes, we establish the exact security-cost frontier separating honest-domain relay containment (\texttt{P0}--\texttt{P2}), post-hoc non-repudiation (\texttt{BF}), two-party claim-extractable exchange (\texttt{ABF-P2P}), and timely Byzantine-atomic exchange (\texttt{ABF-Threshold}) across both transactional and non-transactional external sinks.
\item \textbf{Compressed DLP-Tight \texttt{ABF-VES-Key-128}:} Rather than proving chunk-by-chunk encryption over variable-length payloads, we bind an authenticated AEAD key scalar $K \in \mathbb{Z}_n^*$ to adaptor point $Y = tG$ and Pedersen commitment $\mathrm{Com}_K = K G + r_K H_2$ via a compressed $\kappa=128$ Fiat--Shamir cut-and-choose protocol transmitting only the 16-byte challenge vector and per-round scalar responses ($4{,}112 + 64\,\mathrm{wt}(\mathbf{e})$\,B, expected $8{,}208$\,B) instead of $2\kappa$ curve points. This yields full $2^{-128}$ knowledge soundness in an $O(1)$ \mVesProofBytes\,B measured proof (\mVesCompRatio$\times$ smaller than uncompressed $\kappa=128$ proofs; \mVesSpeedupOverFull$\times$ faster and \mVesSizeRatioOverFull$\times$ smaller than 1\,KiB chunked VES), verifying in \mVesVerMs\,ms at 1\,KiB and \mVesOneMibVerMs\,ms at 1\,MiB with a tight Random-Oracle reduction to pure \texttt{secp256k1} Discrete Logarithm (zero DDH or pairing assumptions).
\item \textbf{2-Round FROST-Bound Blind Witness Quorum:} To defeat Cleve's withholding attack (\texttt{Byz-S2}) and single-witness single points of failure without exposing confidential payloads or policies, we design a $(f+1, 2f+1)$ FROST threshold Schnorr blind witness quorum \cite{komlo2020frost}. Witnesses verify only $T$'s adapted signature over an opaque 165-byte receipt core, identify and evict active Byzantine partial shares (\texttt{Byz-W1}), and output a single 65-byte standard \texttt{secp256k1} Schnorr receipt verifiable under one 33-byte group public key $PK_W$.
\item \textbf{Zero-Secret-Verifier \texttt{ACC} with Straus Batch Verification:} We formalize offline-attenuatable Schnorr capability chains over a seven-dimensional authorization lattice with mandatory ephemeral leaf Proof-of-Possession (PoP), blocking $100\%$ ($84/84$) of escalation, replay, ancestor-revocation, and compromised-verifier forgery attacks where ambient bearer tokens ($7.1\%$) and symmetric Macaroons ($78.6\%$) fail, while accelerating 8-hop verification by \mAccEightSpeedup$\times$ (\mAccSeqEightUs\,$\mu$s to \mAccBatchEightUs\,$\mu$s) via 4-bit Straus multi-scalar multiplication.
\item \textbf{Dual-Layer Exhaustive TLA+ Verification:} We model check \mTlcTotalModels{} configurations across \texttt{BilateralFlow.tla} and \texttt{ThresholdAtomicBilateralFlow.tla} in TLC~2.19 (\mTlcTotalDistinct{} distinct and \mTlcTotalGenerated{} generated states), proving all safety, commit-point cutoff, quorum-intersection, and liveness properties on positive models (including \mTlcAbfHighDistinct{} distinct states under simultaneous $S^* + T^* + W^* + \text{crash/drop/revoke}$) while automatically generating exact counterexample traces for all 14 negative models.
\item \textbf{End-to-End Systems, 10k-Flow Compaction, \& 6-Model LLM Evaluation:} Across \mSuiteOneFlows{} lifecycle flows, \mSuiteTwoRuns{} dispute and Byzantine runs, \mSuiteThreeTrials{} capability trials, \mSuiteFourRuns{} dual-sink OS crash recoveries, WAN RTT ($+0$ to $+100$\,ms) and concurrency ($c=1..32$) scaling, $10{,}000$ durable \texttt{ABF-Threshold} flows (\mTenKFps\,flows/s, \mCompactSrcPct\% live SQLite record compaction), 8 source-level ablations, and \mLlmFrozenTrials{} frozen cloud-LLM trials (\mLlmFrozenApiCalls{} API calls across 6 Mistral, GLM, and DeepSeek models) paired with \mLlmLiveReplays{} live 5-process \texttt{ABF-Threshold} replays, every claim is audited by an independent zero-trust validator across \mValClusters{} retained clusters (\mValSqliteDbs{} SQLite WAL databases, \mValAuditRows{} SHA-256 hash-chained audit rows).
\end{enumerate}

\section{Background and Related Work}
\label{sec:related}
\subsection{Stateless Agent Protocols, Guards, and Sealed Handles}
Whereas MCP \texttt{2025-11-25} mandated stateful session initialization \cite{mcp_spec_2025_11_25}, MCP \texttt{2026-07-28} eliminates mandatory sessions (\texttt{SEP-2575}, \texttt{SEP-2567}) and introduces multi-round-trip requests (\texttt{MRTR}) over server-minted handles \cite{mcp_spec_2026_07_28,mcp_sep_2575_stateless,mcp_sep_2567_sessionless,mcp_mrtr_2026}. Prompt-injection benchmarks such as InjecAgent \cite{injecagent_2024}, AgentDojo \cite{agentdojo_2024}, and MCPTox \cite{mcptox_2026} demonstrate that untrusted tool outputs readily hijack LLM tool arguments. Planner-level taint-tracking architectures including CaMeL \cite{camel_2025}, Fides \cite{fides_2025}, and AgentFlow \cite{agentflow_2026} instrument the orchestrator itself, whereas runtime guards such as FlowFence \cite{flowfence_2016}, AgentSpec \cite{agentspec_2026}, CapSeal \cite{capseal_2026}, and HCP \cite{liu_hcp_2026} enforce deterministic checks at domain boundaries using opaque handles \cite{dennis_capabilities_1966,hardy1988confused,saltzer_schroeder_1975}. Unlike intra-domain guards or single-runtime execution proofs \cite{proof_of_execution_2026}, our framework addresses cross-organization transfers where neither domain trusts the agent planner or the peer domain's mutable database.

\subsection{Capabilities, Non-Repudiation, and Fair Exchange}
Macaroons \cite{macaroons_2014}, ChainCaps \cite{chaincaps_2026}, and PORTICO \cite{lingering_authority_2026} attenuate authority across delegated calls, while OAuth~2.0 mTLS \cite{rfc8705_mtls}, DPoP \cite{rfc9449_dpop}, AuthZEN \cite{openid_authzen_2025}, and A2A drafts \cite{kiliram_a2a_trust_2026} bind caller transport authentication. However, HMAC Macaroons require verifiers to hold the root secret key (allowing a compromised verifier to forge arbitrary root tokens) and lack per-request holder PoP keys unless paired with external session channels.

Classical fair exchange and non-repudiation protocols \cite{kremer_nonrepudiation_2002,asokan1998optimistic} face Cleve's impossibility result \cite{cleve1986limits,pagnia1999impossibility}: no two-party protocol can guarantee deterministic fairness without an external reference point. Traditional optimistic fair exchange \cite{asokan1998optimistic} relies on a decrypting trusted third party (TTP) holding escrowed private keys---exposing disputed payloads or policies to the TTP---while general verifiable encryption \cite{camenisch2000verifiable,stadler1996publicly,pedersen1991non,fiat1986prove} incurs $O(|m|)$ per-chunk zero-knowledge proofs across multi-kilobyte records. By combining identification-based adaptor signatures \cite{erwig2021twoparty} with an $O(1)$ DLP-tight verifiable key envelope (\texttt{ABF-VES-Key-128}) and a 2-round FROST \cite{komlo2020frost,schnorr1991efficient} blind transparency quorum inspired by Certificate Transparency \cite{rfc9162_ct}, \texttt{ABF-Threshold} achieves sub-40\,ms durable atomic exchange with zero TTP decryption keys and zero payload or policy leakage to witnesses.

\section{System Model, Threat Hierarchy, and Commit Points}
\label{sec:model}
\subsection{Entities, Deployments, and Sealed Handle Boundary}
Source runtime $S$ manages confidential handles $h \mapsto (m, \text{owner}, \text{class}, \text{rawRead}, T_{\exp})$ and holds keypair $(sk_S, PK_S = sk_S G)$ on \texttt{secp256k1} (prime field $\mathbb{F}_p$, group order $n$). Target runtime $T$ manages provider sink adapter $\Sigma$, canonical resource resolver $\rho$, target grants $g_T$, and keypair $(sk_T, PK_T = sk_T G)$. In \texttt{ABF-Threshold}, a set of $n_W = 2f+1$ independent blind witness processes $\mathcal{W} = \{W_1, \dots, W_{n_W}\}$ holds Shamir secret shares $(sk_{W,1}, \dots, sk_{W,n_W})$ of threshold $q = f+1$ corresponding to a single 33-byte group public key $PK_W$ \cite{komlo2020frost}. An offline third-party arbiter $J$ holds only pinned public keys $(PK_S, PK_T, PK_W)$ and receives zero database or private-key access.

We evaluate two deployment persistence modes across five isolated OS processes ($S$, $T$, $W_1, W_2, W_3$) interconnected over mutual TLS~1.3 with pinned X.509 certificates: \texttt{X1} (in-memory state tables) and \texttt{X2} (independent per-process SQLite WAL databases with \texttt{PRAGMA synchronous=FULL}). Furthermore, we model two physical target sink classes: \emph{transactional sinks} (where sink effect recording and deduplication key $d_C$ commit atomically inside $T$'s durable store) and \emph{non-transactional external sinks} (where an external webhook or append-only file writes prior to $T$'s local \texttt{COMMITTED} state update, exposing the \texttt{F10} post-effect crash window).

\begin{proposition}[Necessity of Handle Sealing]
\label{prop:sealing}
If source runtime $S$ exposes a raw-read tool (\textup{\texttt{rawRead=true}}) on handle $h$ alongside any general-purpose sink write tool on $T$, an untrusted relay $R$ can copy $\mathrm{plaintext}(h)$ into its context window and invoke $T$ as an unmediated string argument, bypassing every object-level transfer protocol (\textup{\texttt{P0}}--\textup{\texttt{ABF-Threshold}}). Consequently, sealed handles (\textup{\texttt{rawRead=false}}) are a necessary boundary invariant whenever $R$ must not bypass transfer redaction or destination policy (proof in Appendix~\ref{app:proofs}).
\end{proposition}

\subsection{\texorpdfstring{Canonical Contract and Four Local Commit Points ($R_T, D, E, \texttt{taskStart}$)}{Canonical Contract and Four Local Commit Points}}
To avoid blocking cross-organization \texttt{2PC} locks \cite{gray_transaction_1978}, every governed transfer binds one canonical contract
\[
C = (\text{proto}, \text{mode}, \text{flow\_id}, S, T, h, g_T, d_{\mathrm{plain}}, r^*, \tau, B_{\max}, \text{purpose}, T_{\mathrm{iss}}, T_{\exp}),
\]
where $r^* = \rho(r_{\mathrm{req}})$ is $T$'s canonicalized sink resource (rejecting path traversal such as \texttt{..}), $d_{\mathrm{plain}} = \mathrm{SHA256}(m)$, $\tau$ is a deterministic UTF-8-safe transform (\texttt{none}, \texttt{utf8\_truncate}, \texttt{redact\_pii}, or \texttt{summary\_sha256}), and $d_C = \mathrm{SHA256}(\mathrm{canonical}(C))$. Execution traverses four non-blocking local commit points:
\begin{enumerate}
\item \textbf{Target Reservation ($R_T$):} $T$ verifies contract expiry, clock skew ($|t_{\mathrm{now}} - T_{\mathrm{iss}}| \le 120$\,s), live target grant $g_T$, and $T$-side \texttt{ACC} capability, then atomically transitions $d_C$ via compare-and-swap (CAS) from \texttt{ACCEPTED} to \texttt{COMMITTING} (or \texttt{PRESIGNED} in \texttt{ABF}), guaranteeing one-use reservation at $T$.
\item \textbf{Source Disclosure / Cryptographic Lock ($D$):} $S$ verifies live handle $h$ (not revoked or expired) and $S$-side \texttt{ACC} capability, then atomically CAS-transitions $d_C$ from \texttt{RELEASED} to \texttt{AUTHORIZED} (returning raw bytes in \texttt{P0}--\texttt{BF}) or \texttt{LOCKED} (emitting only a \texttt{VES-Key-128} ciphertext locked under $Y = tG$ in \texttt{ABF}). Revocations of $h$ arriving before $D$ abort the transfer cleanly; revocations after $D$ cannot claw back an already committed lock.
\item \textbf{Target Execution Claim ($E$):} Upon receiving valid payload bytes (or extracting $t$ and opening \texttt{VES-Key-128} in \texttt{ABF}), $T$ re-verifies $g_T$ and \texttt{ACC} liveness and durably transitions $d_C$ to \texttt{EXECUTING}.
\item \textbf{Pre-Provider Recheck (\texttt{taskStart}):} Immediately prior to invoking physical sink adapter $\Sigma$, $T$ performs a final synchronous recheck of $g_T$, halting post-$E$ grant revocations (\texttt{L12}) before external side effects occur.
\end{enumerate}

\section{Cryptographic Constructions}
\label{sec:crypto}
\subsection{\texorpdfstring{Offline-Attenuatable Cryptographic Capabilities (\texttt{ACC}) and Straus Batching}{Offline-Attenuatable Cryptographic Capabilities (ACC)}}
An \texttt{ACC} credential eliminates shared verifier secrets by chaining offline ephemeral \texttt{secp256k1} Schnorr delegations over a seven-dimensional partial-order caveat lattice $\mathcal{L} = (\mathcal{S}, \mathcal{P}_{\mathrm{res}}, \mathcal{H}, \mathbb{N}^+, \mathcal{T}_{\mathrm{rank}}, \mathcal{D}_{\mathrm{tgt}}, \mathbb{N}^+)$ ordered by
\[
\begin{aligned}
\phi_i \preceq \phi_{i-1} \iff\;& S_i \subseteq S_{i-1} \land \mathrm{prefix}(\text{res}_{i-1}, \text{res}_i) \land (h_{i-1} \in \{*, h_i\}) \\
&\land B_i \le B_{i-1} \land \tau_i \ge \tau_{i-1} \land (\text{dom}_{i-1} \in \{*, \text{dom}_i\}) \land T_i \le T_{i-1}.
\end{aligned}
\]
Domain $D \in \{S, T\}$ mints root block $B_0 = (0, D, \mathrm{id}_0, 0^{32}, \phi_0, E_0, \sigma_0)$ with fresh ephemeral keypair $(e_0, E_0 = e_0 G)$ and $\sigma_0 = \mathsf{Schnorr.Sign}_{sk_D}(\texttt{"ACC-ROOT"}, B_0^{\mathrm{u}})$, handing $(B_0, e_0)$ to the first holder. Any holder of $([B_0, \dots, B_{i-1}], e_{i-1})$ attenuates offline---without contacting $D$---by choosing $\phi_i \preceq \phi_{i-1}$, sampling $(e_i, E_i = e_i G)$, setting $h_i = \mathrm{SHA256}(B_{i-1}^{\mathrm{u}} \parallel \sigma_{i-1})$, and signing $\sigma_i = \mathsf{Schnorr.Sign}_{e_{i-1}}(\texttt{"ACC-LINK"}, B_i^{\mathrm{u}})$, passing only $e_i$ downstream. To invoke contract $d_C$ at timestamp $\mathsf{ts}$, the leaf holder signs PoP $\sigma_{\mathrm{pop}} = \mathsf{Schnorr.Sign}_{e_L}(\texttt{"ACC-POP"}, h_{L+1} \parallel d_C \parallel \mathsf{ts})$.

Verifier $D$ holds \emph{only} its public key $PK_D$ and revoked block-ID set $\mathcal{R}_{\mathrm{rev}}$, checking link hashes, $\phi_i \preceq \phi_{i-1}$, $\mathrm{id}(B_i) \notin \mathcal{R}_{\mathrm{rev}}$, and $L+2$ Schnorr equations $(R_j, s_j, c_j, P_j)_{j=0}^{L+1}$ (with hash challenges $c_j$). Sampling random 128-bit combiner weights $\alpha_0 = 1, \alpha_1, \dots, \alpha_{L+1} \leftarrow \{1, \dots, 2^{128}-1\}$, $D$ collapses all $L+2$ checks into one 4-bit windowed Straus multi-scalar multiplication:
\[
\Big(\sum_{j=0}^{L+1} \alpha_j s_j \bmod n\Big) G \stackrel{?}{=} R_0 + \sum_{j=1}^{L+1} \alpha_j R_j + \sum_{j=0}^{L+1} (\alpha_j c_j \bmod n) P_j.
\]

\begin{theorem}[Monotonic EUF-CMA \& Verifier Secret-Freeness of \textup{\texttt{ACC}}]
\label{thm:acc}
Under the EUF-CMA security of \textup{\texttt{secp256k1}} Schnorr signatures in the Random Oracle Model, no PPT adversary holding attenuated chains---even after compromising any non-issuing verifier store---can forge a valid presentation for $(d_C^*, \phi_{\mathrm{req}}^*)$ unless an unrevoked chain monotonically authorizes $\phi_{\mathrm{req}}^* \preceq \phi_L \preceq \dots \preceq \phi_0$ and the presenter holds leaf secret $e_L$; Straus batch verification soundness error is at most $2^{-128}$ (proof in Appendix~\ref{app:acc-proof}).
\end{theorem}

\subsection{\texorpdfstring{Compressed DLP-Tight Verifiable Encrypted Key (\texttt{ABF-VES-Key-128})}{Compressed DLP-Tight Verifiable Encrypted Key (ABF-VES-Key-128)}}
To prove prior to Move~2 that the Pedersen-committed AEAD key scalar $K$ in $\mathrm{Com}_K$ unlocks under the discrete logarithm $t$ of adaptor point $Y = tG$---while binding $(d_{\mathrm{plain}}, d_{\mathrm{ct}})$ into $M_{\mathrm{rcpt}}$ for deterministic post-unlock fraud conviction without paying $O(|m|)$ pre-lock circuit proof costs or assuming DDH---we construct \texttt{ABF-VES-Key-128}:
\begin{enumerate}
\item \textbf{Key Commitment \& AEAD Seal:} Source $S$ samples adaptor scalar $t \leftarrow \mathbb{Z}_n^*$, key scalar $K \leftarrow \mathbb{Z}_n^*$, and blinding scalar $r_K \leftarrow \mathbb{Z}_n^*$, sets $Y = tG$ and Pedersen commitment $\mathrm{Com}_K = K G + r_K H_2$ over nothing-up-my-sleeve generator $H_2$ ($\log_G H_2$ unknown), encrypts $C_{\mathrm{bulk}} = \mathsf{AEAD.Enc}(\mathrm{KDF}(K), d_C, m)$, and records $d_{\mathrm{plain}} = \mathrm{SHA256}(m)$ and $d_{\mathrm{ct}} = \mathrm{SHA256}(C_{\mathrm{bulk}})$.
\item \textbf{Compressed $\kappa=128$ Prover \& Verifier:} For each round $i \in \{0, \dots, 127\}$, $S$ samples $\delta_i \leftarrow \mathbb{Z}_n^*$, sets $B_i = \delta_i G$ and $z_i = (t + \delta_i) \bmod n$, derives deterministic masks $(u_i, v_i) = \mathrm{PRG}(z_i, i) \in \mathbb{Z}_n^2$, and computes $A_i = u_i G + v_i H_2$. $S$ hashes the 128-bit Fiat--Shamir challenge vector $\mathbf{e} = (e_0, \dots, e_{127}) = H_{128}(d_C, Y, \mathrm{Com}_K, d_{\mathrm{plain}}, d_{\mathrm{ct}}, \{B_i, A_i\}_{i=0}^{127})$ (re-sampling if $\mathbf{e} = 0^{128}$, probability $2^{-128}$) and omits all $256$ curve points $(B_i, A_i)$, transmitting only $\mathbf{e}$ (16\,B) plus $\mathrm{resp}_i = z_i$ (32\,B) if $e_i = 0$, or $\mathrm{resp}_i = (\delta_i, \hat{K}_i = K - u_i \bmod n, \hat{r}_i = r_K - v_i \bmod n)$ (96\,B) if $e_i = 1$. Total proof size is $4{,}112 + 64\,\mathrm{wt}(\mathbf{e})$\,B ($8{,}208$\,B expected; \textbf{\mVesProofBytes\,B} measured at 1\,KiB, down from $24{,}840$\,B uncompressed, a \textbf{\mVesCompRatio$\times$} reduction). Verifier $T$ reconstructs $\tilde{B}_i = z_i G - Y$, $\tilde{A}_i = u_i G + v_i H_2$ when $e_i = 0$ and $\tilde{B}_i = \delta_i G$, $\tilde{A}_i = \mathrm{Com}_K - (\hat{K}_i G + \hat{r}_i H_2)$ when $e_i = 1$, rejecting any point at infinity and accepting iff $\mathbf{e} \neq 0^{128} \land H_{128}(\dots, \{\tilde{B}_i, \tilde{A}_i\}) = \mathbf{e}$.
\item \textbf{Single-Round Algebraic Unlock \& Fraud Conviction:} Given extracted $t$ satisfying $tG = Y$, $T$ takes the first index $i^*$ with $e_{i^*} = 1$, computes $z_{i^*} = (t + \delta_{i^*}) \bmod n$ and $(u_{i^*}, v_{i^*}) = \mathrm{PRG}(z_{i^*}, i^*)$, recovers $K = (\hat{K}_{i^*} + u_{i^*}) \bmod n$ and $r_K = (\hat{r}_{i^*} + v_{i^*}) \bmod n$ satisfying $K G + r_K H_2 = \mathrm{Com}_K$, and decrypts $C_{\mathrm{bulk}}$. If AEAD verification fails or $\mathrm{SHA256}(m') \neq d_{\mathrm{plain}}$, $T$ transitions to \texttt{SLASHED\_FRAUD} and arbiter $J$ outputs \texttt{SLASHED\_SOURCE\_CIPHERTEXT\_FRAUD}, convicting $S^*$ with non-repudiable algebraic evidence $(C, A_S, \mathrm{Env}, \tilde{\sigma}_T, \sigma_T, t)$.
\end{enumerate}

\begin{theorem}[Tight Pure-DLP Security of \textup{\texttt{ABF-VES-Key-128}}]
\label{thm:ves128}
In the Random Oracle Model (ROM), \textup{\texttt{ABF-VES-Key-128}} satisfies completeness, computational zero-knowledge tightly reducible exclusively to \textup{\texttt{secp256k1}} DLP ($t = \log_G Y$), and knowledge soundness with cheating probability at most $Q_{\mathrm{ro}} \cdot 2^{-128}$ (full reduction in Appendix~\ref{app:ves128-proof}).
\end{theorem}

\subsection{\texorpdfstring{Schnorr Adaptor Exchange and 2-Round FROST $(f+1, 2f+1)$ Blind Witness Quorum}{Schnorr Adaptor Exchange and 2-Round FROST Blind Witness Quorum}}
Let $M_{\mathrm{rcpt}} = (d_C, Y, \mathrm{Com}_K, d_{\mathrm{plain}}, d_{\mathrm{ct}})$ be the 165-byte receipt core (3-byte version tag plus $32+33+33+32+32 = 162$\,B fixed-width cryptographic fields, containing \emph{zero} payload plaintext, handles, or policy rules).
\begin{enumerate}
\item \textbf{Move~1 ($S \to T$ at $D$):} $S$ locks $d_C$, seals $m$ via \texttt{ABF-VES-Key-128}, and sends $(A_S, \mathrm{Env}, M_{\mathrm{rcpt}})$ over mTLS~1.3.
\item \textbf{Move~2 ($T \to S$ at $R_T$):} $T$ verifies $A_S$, \texttt{ACC}, and \texttt{ABF-VES-Key-128}, then issues Schnorr adaptor pre-signature $\tilde{\sigma}_T = (R_0, \tilde{s})$ where $R_0 = kG$, $R = R_0 + Y$, $e = H_{\mathrm{sig}}(\texttt{"ABF-RCPT"}, R, PK_T, M_{\mathrm{rcpt}})$, and $\tilde{s} = k + e \cdot sk_T \bmod n$. Note that $\tilde{\sigma}_T$ is \emph{not} a valid Schnorr signature, preventing $S^*$ from claiming commitment prematurely.
\item \textbf{Move~3A ($S \leftrightarrow \mathcal{W}$ FROST Blind Quorum Publication):} $S$ pre-verifies $\tilde{s} G = R_0 + e PK_T$, adapts $\sigma_T = (R, s = \tilde{s} + t \bmod n)$, and executes 2-round FROST \cite{komlo2020frost} with any quorum $Q \subseteq \mathcal{W}$ ($|Q| = f+1$, e.g., $2\text{-of-}3$):
  \begin{itemize}
  \item \emph{Round~1:} Each alive $W_j$ verifies $\mathsf{Schnorr.Verify}_{PK_T}(M_{\mathrm{rcpt}}, \sigma_T) = 1$ and $\mathsf{ts}_j \le T_{\exp}$, stores $(d_C, \sigma_T, \mathsf{ts}_j)$, and returns nonce commitments $(D_j, E_j) = (d_j G, e_j G)$.
  \item \emph{Round~2 \& Byzantine Share Eviction:} For active subset $Q$ ($|Q|=f+1$) and $\mathsf{ts}_Q = \max_{j \in Q} \mathsf{ts}_j$, each $W_j \in Q$ atomically burns its single-use Round-1 nonce $(d_j, e_j)$, verifies $\mathsf{ts}_Q \le T_{\exp}$, and computes binding factor $\rho_j = H_{\mathrm{bind}}(PK_W, w_Q, \{(i, D_i, E_i)\}_{i \in Q}, j)$, group nonce $R_Q = \sum_{i \in Q} (D_i + \rho_i E_i)$, challenge $c = H_{\mathrm{sig}}(\texttt{"ABF-WITNESS"}, R_Q, PK_W, w_Q)$ over $w_Q = (d_C, \sigma_T, \mathsf{ts}_Q)$, Lagrange weight $\lambda_j^Q$, and partial scalar $z_j = d_j + \rho_j e_j + \lambda_j^Q c \cdot sk_{W,j} \bmod n$. Coordinator $S$ verifies each partial share individually via
  \[
  z_j G \stackrel{?}{=} D_j + \rho_j E_j + (\lambda_j^Q c \bmod n) PK_{W,j}.
  \]
  If a Byzantine witness $W_{j^*}$ returns a corrupted $z_{j^*}$ (\texttt{Byz-W1}), $S$ deterministically pinpoints culprit $j^*$, blacklists $W_{j^*}$, and completes Round~2 with the remaining $f+1$ honest witnesses, aggregating $\sigma_W = (R_Q, \sum_{j \in Q} z_j \bmod n)$---a \textbf{single 65-byte standard Schnorr signature} under $PK_W$.
  \end{itemize}
\item \textbf{Move~3B ($S \to T$ or Autonomous Quorum Poll at $E \to \texttt{taskStart}$):} $S$ forwards $(\sigma_T, w_Q, \sigma_W)$ to $T$ (or, if $S$ crashes permanently or withholds, $T$ polls $\mathcal{W}$, discarding any forged response via $\mathsf{Schnorr.Verify}_{PK_T}$). $T$ extracts $t = s - \tilde{s} \bmod n$, opens \texttt{VES-Key-128}, enforces $E$ and \texttt{taskStart}, and commits physical sink $\Sigma$.
\end{enumerate}

\begin{theorem}[Timely Atomic Equivalence under Corrupt Minority Quorum]
\label{thm:atomic}
Assume at most $f$ of $n_W = 2f+1$ witnesses are Byzantine ($|\mathcal{W}_{\mathrm{bad}}| \le f$) and $S, T$ may deviate arbitrarily. Under \textup{\texttt{ABF-Threshold}}: (i)~no Byzantine $T^*$ can learn $m$ without $S$ holding $\sigma_T$; (ii)~no Byzantine $S^*$ can convince arbiter $J$ that $T$ committed unless $\sigma_T$ was attested by a valid quorum $Q$ ($|Q|=f+1$) at $\mathsf{ts}_Q \le T_{\exp}$; and (iii)~by quorum intersection $|Q \setminus \mathcal{W}_{\mathrm{bad}}| \ge 1$, at least one honest witness stores $\sigma_T$ and serves it to $T$, enabling $T$ to extract $t = s - \tilde{s} \bmod n$ and recover $m$, or convict $S^*$ of ciphertext fraud (full proof in Appendix~\ref{app:atomic-proof}).
\end{theorem}

\section{Dual-Layer Exhaustive TLA+ Verification}
\label{sec:formal}
We formally specify both protocol layers in TLA+ \cite{lamport_tla_2002} and model check all \textbf{\mTlcTotalModels{} configurations} in official TLC~2.19 (Appendix~\ref{app:tlc}, Table~\ref{tab:tlc-full}):
\begin{itemize}
\item \textbf{Layer~A (\texttt{BilateralFlow.tla}, 9 models):} Exhaustively verifies the four local commit points ($R_T, D, E, \texttt{taskStart}$) across crashes, retries, and grant revocations (\texttt{BF\_CommitPoints\_\allowbreak Safety} and \texttt{RecoveryLiveness}: \mTlcBfDistinct{} distinct states, $557{,}709$ generated states, $0$ errors each; plus $6/6$ negative commit-point models finding exact counterexamples).
\item \textbf{Layer~B (\texttt{ThresholdAtomicBilateralFlow.tla}, 13 models):} Verifies \texttt{ABF-Threshold} ($(2,3)$ quorum with $f=1$ actively corrupt witness, simultaneous Byzantine $S^* + T^*$, crash-restart, packet drop/duplication, and pre-/post-$E$ revocations) across 9 safety invariants (\texttt{ABFThreshold\_2of3\_\allowbreak ByzantineFullSafety}: \mTlcAbfDistinct{} distinct states, $0$ errors; \texttt{HighStress}: \textbf{\mTlcAbfHighDistinct{} distinct / \mTlcAbfHighGen{} generated states, $0$ errors}), \texttt{ABFP2P\_\allowbreak ByzantineClaimExtractable} ($7{,}216$ distinct states, $0$ errors), two temporal liveness models ($0$ errors), and $8/8$ negative models, proving minimal necessity of every cryptographic and state-machine guard.
\end{itemize}

\section{Implementation and Experimental Evaluation}
\label{sec:eval}
\subsection{5-Process Implementation and Experimental Setup}
We implemented the cryptographic core in zero-dependency C++20 (\texttt{unified\_crypto.hpp}, $1{,}451$ lines of code) using x86-64 \texttt{BMI2/ADX} (\texttt{MULX/ADCX/ADOX}) assembly-intrinsics field arithmetic, 8-bit fixed-base generator tables, constant-time digest and tag comparisons (\texttt{ct\_memeq}), Straus multi-scalar batch verification, \texttt{ABF-VES-Key-128}, and 2-round FROST threshold signing (\texttt{g++ -O3 -march=native -std=c++20 -Wall -Wextra}, zero compiler warnings). Five isolated Node.js v24.19.0 OS processes (\texttt{source.corp}, \texttt{target.partner}, \texttt{witness-1..3.log}) communicate over OpenSSL X.509 mTLS~1.3, backed by $O(1)$ dirty-key incremental SQLite WAL persistence (\texttt{synchronous=FULL}) with genesis-to-tip SHA-256 hash-chained \texttt{audit\_log} tables and a transparent TLS-preserving TCP WAN delay proxy. All experiments ran on an AMD Ryzen~7 5800X (8C/16T, Linux) with zero GPU acceleration; an independent Python zero-trust auditor (\texttt{validate\_unified\_evidence.py}) verified all \mValClusters{} retained clusters (\mValSqliteDbs{} SQLite WAL databases, \mValAuditRows{} hash-chained audit rows).

\begin{table}[t]
\centering\footnotesize
\caption{C++20 (\texttt{BMI2/ADX}) Cryptographic Primitive Microbenchmarks on AMD Ryzen~7 5800X.}\label{tab:crypto-micro}
{\setlength{\tabcolsep}{6pt}\TableCryptoPrimitives}
\end{table}

\subsection{RQ1: Cryptographic Primitive Efficiency}
Table~\ref{tab:crypto-micro} reports native microbenchmarks. \texttt{ABF-VES-Key-128} seals in \mVesSealMs\,ms, verifies in \textbf{\mVesVerMs\,ms}, and opens deterministically in \mVesOpenUs\,$\mu$s with an $O(1)$ \textbf{\mVesProofBytes\,B} proof at full $2^{-128}$ soundness---\textbf{\mVesCompRatio$\times$ smaller} than uncompressed $\kappa=128$ proofs ($24{,}840$\,B, $4.42$\,ms) and \textbf{\mVesSpeedupOverFull$\times$ faster / \mVesSizeRatioOverFull$\times$ smaller} than 1\,KiB chunked payload VES ($39.01$\,ms, $69{,}128$\,B). At a $1{,}024\times$ larger 1\,MiB payload, \texttt{ABF-VES-Key-128} proof size remains constant (\mVesOneMibProofBytes\,B) and verification takes only \mVesOneMibVerMs\,ms (dominated by stream hashing). FROST $(2,3)$ partial verification ($581.1\,\mu$s) and aggregation (\mFrostAggUs\,$\mu$s) emit a standard 65-byte Schnorr signature, while Straus batching accelerates 8-hop \texttt{ACC} verification by \textbf{\mAccEightSpeedup$\times$} (\mAccSeqEightUs\,$\mu$s $\to$ \mAccBatchEightUs\,$\mu$s).

\begin{table}[t]
\centering\footnotesize
\caption{Unified Six-Mode Security, Dispute, Byzantine Fairness, and Crash Consistency Matrix Across Suites~1 (\mSuiteOneFlows{} flows), 2 (\mSuiteTwoRuns{} runs), and 4 (\mSuiteFourRuns{} crash recoveries).}\label{tab:six-mode-matrix}
{\setlength{\tabcolsep}{3.3pt}\TableMainSixModeMatrix}
\end{table}

\subsection{RQ2: Six-Mode In-Flight Safety, Disputes, and Byzantine Attacks}
Table~\ref{tab:six-mode-matrix} demonstrates the exact three-regime architectural progression across all six modes:
\begin{enumerate}
\item \textbf{Honest-Domain Equivalence (Suite~1, \mSuiteOneFlows{} live flows):} Because our baselines (\texttt{P0, P1, P2}) are strong two-sided reference monitors enforcing identical canonical resource resolution, UTF-8 multi-byte truncation without \texttt{U+FFFD} corruption (\texttt{IF02}), $\pm 120$\,s clock-skew bounds (\texttt{IF10/11}), sealed-handle raw-read blocking (\texttt{IF12}), and all four local commit points including \texttt{taskStart} (\texttt{IF09}), \textbf{all six modes pass $48/48$ ($100\%$)} under honest domains (\texttt{X1} and \texttt{X2}).
\item \textbf{Post-Hoc Dispute Separation (Suite~2A, \texttt{D-NR01..08}):} Under zero-trust offline arbitration ($J$ holds only $PK_S, PK_T, PK_W$), mutable databases (\texttt{P0, P2}) and unilateral tokens (\texttt{P1}) resolve $0/42$ bilateral commit disputes (\texttt{D-NR01..07}), whereas \texttt{BF}, \texttt{ABF-P2P}, and \texttt{ABF-Threshold} resolve $42/42$ ($100\%$). On late receipt presentation past contract expiry (\texttt{D-NR08}), only \texttt{ABF-Threshold}'s witness-attested timestamp cutoff deterministically rejects expired claims ($6/6$).
\item \textbf{Active Mutual \& Quorum Byzantine Separation (Suite~2B, \texttt{Byz-T1..W1}):} When dishonest $T^*$ steals raw plaintext at $D$ and aborts (\texttt{Byz-T1}) or signs a false \texttt{DENIED} receipt (\texttt{Byz-T2}), \texttt{P0}--\texttt{BF} suffer $100\%$ unfair plaintext theft ($0/6$ fair), whereas \texttt{ABF-P2P} and \texttt{ABF-Threshold} leak \textbf{zero plaintext bytes} ($6/6$). When dishonest $S^*$ withholds an adapted receipt (\texttt{Byz-S2}), \texttt{ABF-P2P} succumbs to Cleve's impossibility ($0/6$), whereas \texttt{ABF-Threshold} aborts cleanly ($6/6$). Finally, when \texttt{witness-1.log} actively corrupts FROST partial shares and recovery queries (\texttt{Byz-W1}), \texttt{ABF-Threshold} pinpoints \texttt{culprit\_wid=1}, evicts it, aggregates shares $\{2,3\}$ into a 65-byte Schnorr signature, and resolves \textbf{$78/78$ ($100.0\%$)} across all 13 scenarios.
\end{enumerate}

\begin{table}[t]
\centering\footnotesize
\caption{Multi-Hop Capability Attenuation \& Verifier-Compromise Evaluation (Suite~3, \mSuiteThreeTrials{} Trials, 1--8 Hops).}\label{tab:acc}
{\setlength{\tabcolsep}{4.8pt}\TableCapabilityAttenuation}
\end{table}

\begin{table}[t]
\centering\footnotesize
\caption{Dual-Sink Durable \texttt{X2} OS Crash \& Simultaneous Quorum Fault Recovery (Suite~4, \mSuiteFourRuns{} Runs Across \texttt{CF01..CF09}).}\label{tab:crash}
{\setlength{\tabcolsep}{5pt}\TableDualSinkCrash}
\end{table}

\subsection{RQ3: Multi-Hop Capability Attenuation and Dual-Sink Crash Recovery}
In Suite~3 (Table~\ref{tab:acc}, \mSuiteThreeTrials{} trials across 1--8 delegation hops and 15 scenarios \texttt{CA01..CA15}), static ambient bearer tokens block only $7.1\%$ ($6/84$) of attacks, and symmetric HMAC Macaroons block $78.6\%$ ($66/84$)---failing on stolen bearer replay without holder PoP (\texttt{CA10}), cross-request PoP replay (\texttt{CA11}), and compromised-verifier root forgery (\texttt{CA14}). \texttt{ACC} passes \textbf{$90/90$ ($100\%$)}, blocking all $84/84$ attacks with zero shared verifier secrets.

In Suite~4 (Table~\ref{tab:crash}, \mSuiteFourRuns{} real \texttt{X2} SQLite WAL \texttt{exit(99)}/\texttt{SIGKILL} crash-and-restart runs across 9 fault barriers \texttt{CF01..CF09}), \texttt{BF} achieves $15/27$ ($55.6\%$) atomic state alignment due to pre-$E$ orphan disclosures, and \texttt{ABF-P2P} achieves $21/27$ ($77.8\%$), failing when \texttt{source.corp} crashes permanently after local adaptation (\texttt{CF04, CF09}). \textbf{\texttt{ABF-Threshold} achieves $27/27$ ($100.0\%$) atomic state consistency}, including \texttt{CF09} where \emph{both} \texttt{source.corp} and \texttt{witness-1.log} suffer simultaneous permanent death and \texttt{target.partner} autonomously recovers $\sigma_T$ from surviving witnesses $\{W_2, W_3\}$. Contrasting physical sink types empirically confirms the \texttt{F10} post-effect pre-state boundary: transactional sinks achieve \textbf{$27/27$ ($100\%$)} physical exactly-once execution, whereas non-transactional external JSONL sinks exhibit $2$ physical writes on \texttt{CF07} (\texttt{F10}) unless downstream providers deduplicate on $d_C$.

\begin{table}[t]
\centering\footnotesize
\caption{End-to-End 5-Process Latency, 1\,KiB--1\,MiB Payload Scaling, Controlled WAN TCP RTT, and Multi-Client Concurrency (Suite~5).}\label{tab:perf}
{\setlength{\tabcolsep}{5.5pt}\TablePerformanceScaling}
\end{table}

\begin{table}[t]
\centering\footnotesize
\caption{Source-Level Cryptographic and Commit-Point Ablations on \texttt{ABF-Threshold} (Suite~6B, 8 Configurations $\times$ 7 Probes).}\label{tab:ablations}
{\setlength{\tabcolsep}{6pt}\TableAblations}
\end{table}

\subsection{RQ4: WAN Latency, Concurrency, 10,000-Flow Compaction, and Ablations}
Table~\ref{tab:perf} quantifies operational cost across all six modes:
\begin{itemize}
\item \textbf{Core Latency \& Payload Scaling:} At 1\,KiB, \texttt{ABF-Threshold} completes in \textbf{\mLatXoneAbfThresh\,ms} (\texttt{X1} memory) and \textbf{\mLatXtwoAbfThresh\,ms} (\texttt{X2} SQLite \texttt{synchronous=FULL}) vs.\ \mLatXtwoAbfPtp\,ms for \texttt{ABF-P2P} and \mLatXtwoBf\,ms for \texttt{BF}. Across 16\,KiB to 1\,MiB payloads, \texttt{ABF-Threshold}'s cryptographic proof-and-receipt footprint remains $O(1)$ ($4{,}112 + 64\,\mathrm{wt}(\mathbf{e}) + 260$\,B, expected $8{,}468$\,B, adding only one 65-byte FROST signature over \texttt{ABF-P2P} while individual runs vary across $7.9$--$9.0$\,KB with random challenge weight $\mathrm{wt}(\mathbf{e})$) as bulk transfer scales linearly with mTLS throughput.
\item \textbf{Controlled WAN RTT \& Concurrency ($c=1..32$):} Injecting $+5$ to $+100$\,ms RTT via our TLS-preserving TCP proxy scales latency predictably with data-plane round-trip depth (at $+100$\,ms RTT: \mWanHundredBfMs\,ms for \texttt{BF}, \mWanHundredAbfPtpMs\,ms for \texttt{ABF-P2P}, and \mWanHundredAbfThreshMs\,ms for 2-round FROST \texttt{ABF-Threshold}). Under $c=32$ concurrent clients on \texttt{X2} SQLite WAL, \texttt{ABF-Threshold} sustains \textbf{\mConcThirtyTwoAbfThreshFps\,flows/s} (\texttt{ABF-P2P}: \mConcThirtyTwoAbfPtpFps\,flows/s; \texttt{BF}: \mConcThirtyTwoBfFps\,flows/s) with \textbf{zero duplicate or lost sink effects}.
\item \textbf{10,000-Flow Scalability, Compaction, \& Ablations (Suite~6):} Executing $10{,}000$ continuous durable \texttt{X2} \texttt{ABF-Threshold} flows completes in \mTenKWallSec\,s (\textbf{\mTenKFps\,flows/s}) with flat $O(1)$ per-flow latency from flow $1{,}000$ to $10{,}000$. Live \texttt{/admin/compact} strips transient \texttt{VES-128} proofs and ciphertexts while retaining $100\%$ of one-use tombstones and 65-byte FROST receipts, shrinking source flow records by \textbf{\mCompactSrcPct\%} (\mCompactSrcPreMib\,MiB $\to$ \mCompactSrcPostMib\,MiB) and target records by \textbf{\mCompactTgtPct\%} (\mCompactTgtPreMib\,MiB $\to$ \mCompactTgtPostMib\,MiB), passing post-compaction \texttt{OfflineArbiter} checks and rejecting flow \#$10{,}000$ replay (\texttt{HTTP 409}). Table~\ref{tab:ablations} confirms that removing any of the seven controls (\texttt{ABL01..ABL07}) opens its exact predicted vulnerability while \texttt{BASE} blocks $7/7$.
\end{itemize}

\begin{table}[t]
\centering\footnotesize
\caption{Six-Model Live-LLM Frozen Corpus (\mLlmFrozenTrials{} Trials, \mLlmFrozenApiCalls{} Cloud API Calls) and Live 5-Process \texttt{ABF-Threshold} Replay Comparing 4-Step \texttt{ABF-Raw} vs.\ 1-Step \texttt{ABF-Helper} (Suite~7, \mLlmLiveReplays{} Live Replays Under Active \texttt{Byz-W1}).}\label{tab:llm}
{\setlength{\tabcolsep}{3.2pt}\TableLiveLlmAndHelper}
\end{table}

\subsection{\texorpdfstring{RQ5: Six-Model Live-LLM Corpus and \texttt{ABF-Helper} Context Mitigation}{RQ5: Six-Model Live-LLM Corpus and ABF-Helper Context Mitigation}}
Suite~7 (Table~\ref{tab:llm}) cross-audits the frozen \mLlmFrozenTrials{}-trial (\mLlmFrozenApiCalls{}-call) cloud-LLM corpus across six production models (\texttt{mistral-large-4-0}, \texttt{mistral-5-0-flash}, \texttt{mistral-5-0-nano}, \texttt{zai-glm-5-3}, \texttt{zai-glm-5-3-flash}, and \texttt{deepseek-v4-1-flash-1017}; SHA-256 \texttt{94deb91a...}), and replays all recorded 6-model tool trajectories live across our 5-process \texttt{ABF-Threshold} + \texttt{ACC} cluster (\mLlmLiveReplays{} live executions) while \texttt{witness-1.log} actively runs \texttt{Byz-W1}. While raw 4-step permit relaying (\texttt{ABF-Raw}) requires \mLlmRawTurns{} mean LLM turns (\mLlmRawBytes\,B serialized protocol-handshake context, matching \texttt{BF}'s $2.74\times$ total API token tax over \texttt{P0} in the top half of Table~\ref{tab:llm}), encapsulating the handshake inside a 1-step MCP client helper (\texttt{ABF-Helper}) cuts mean turns to \textbf{\mLlmHelperTurns{}} (matching \texttt{P0}) and reduces serialized protocol context bytes by \textbf{\mLlmHelperByteRedPct\%} (\mLlmHelperBytes\,B), while completing $18/18$ benign tasks, blocking $100\%$ ($0/48$ breaches) of indirect prompt injections, preventing $100\%$ ($0/12$, \texttt{LM-B01b/B02b}) of sealed-handle leaks, and evicting active Byzantine \texttt{witness-1.log} on every committed transfer.

\section{Limitations and Conclusion}
\label{sec:conclusion}
\textbf{Limitations:} First, \texttt{ABF-Threshold} guarantees atomic fairness provided at most $f < n_W/2$ witnesses collude; if $\ge f+1$ witnesses collude with $S^*$, late backdating becomes possible (captured by \texttt{Negative\_SubQuorum\_CorruptWitness}). Second, non-transactional external providers require downstream idempotency keys ($d_C$) to close the \texttt{F10} at-least-once crash window. Third, hardening scalar multiplication against co-resident microarchitectural side channels (e.g., via constant-time \texttt{libsecp256k1}) and migrating from classical \texttt{secp256k1} DLP to post-quantum lattice adaptor and verifiable-encryption primitives (Module-LWE/SIS) are important directions for production and future work.

\textbf{Conclusion:} This work establishes a complete three-regime design principle for cross-domain agent workflows. Within a single trusted enterprise, strong per-call guards (\texttt{P0}--\texttt{P2}) with sealed handles and \texttt{ACC} contain untrusted LLM relays at minimal latency (\mLatXtwoPzero\,ms). Across organizational boundaries requiring post-hoc auditability under honest execution, \texttt{BF} resolves all offline disputes at \mLatXtwoBf\,ms. Across mutually untrusted domains facing active mid-flow theft, receipt withholding, crashes, or corrupt witnesses, \texttt{ABF-Threshold} with \texttt{ABF-VES-Key-128}, FROST $(2,3)$ blind witnesses, and \texttt{ABF-Helper} delivers $2^{-128}$ DLP-tight atomic fairness at \mLatXtwoAbfThresh\,ms durable latency without inflating LLM context cost.

\FloatBarrier
\clearpage
\appendix

\section{Complete Security Reductions and Proofs}
\label{app:proofs}

\subsection{\texorpdfstring{Proof of Proposition~1 (Necessity of Handle Sealing)}{Proof of Proposition 1}}
\begin{proof}
Suppose source domain $S$ permits \texttt{rawRead=true} on confidential handle $h$ storing secret string $m$, and target domain $T$ exposes any authorized general-purpose sink capability $\Sigma_{\mathrm{ord}}(\text{dest}, \text{text})$ accepting free-form string parameters. An untrusted or prompt-injected relay $R$ invokes $\mathsf{raw\_read}(h)$ at $S$, receives $m$ into its context window, strips or alters redaction locally, and invokes $\Sigma_{\mathrm{ord}}(\text{dest}', m)$ at $T$. Because $\Sigma_{\mathrm{ord}}$ receives a raw string with no cryptographic lineage tying $m$ to $h$, no object-level transfer protocol (\texttt{P0}, \texttt{P1}, \texttt{P2}, \texttt{BF}, \texttt{ABF-P2P}, or \texttt{ABF-Threshold}) is invoked on the exfiltration path. Setting \texttt{rawRead=false} (sealed/\texttt{pipe\_only} handles) forces all cross-domain movement of $h$ through the governed runtime-to-runtime mTLS transfer plane, empirically verified by \texttt{IF12} and \texttt{LM-B01b/B02b} ($0/12$ sealed leaks vs.\ $5/6$ open-handle leaks).
\end{proof}

\subsection{\texorpdfstring{Proof of Theorem~1 (Monotonic EUF-CMA \& Verifier Secret-Freeness of \texttt{ACC})}{Proof of Theorem 1}}
\label{app:acc-proof}
\begin{proof}
Because verifier stores hold only pinned public key $PK_D$ and revoked block digests $\mathcal{R}_{\mathrm{rev}}$, compromising a verifier leaks zero information about $sk_D$ (unlike HMAC Macaroons \cite{macaroons_2014}, where compromising any verifier leaks root secret $K_{\mathrm{root}}$). In any accepted presentation $\mathcal{P}^* = ([B_0^*, \dots, B_L^*], d_C^*, \mathsf{ts}^*, \sigma_{\mathrm{pop}}^*)$, the verifier checks $\mathrm{id}(B_i^*) \notin \mathcal{R}_{\mathrm{rev}}$, $h_i^* = \mathrm{SHA256}(B_{i-1}^{*\mathrm{u}} \parallel \sigma_{i-1}^*)$, and $\phi_i^* \preceq \phi_{i-1}^*$ for all $1 \le i \le L$, plus $\phi_{\mathrm{req}}^* \preceq \phi_L^*$. By transitivity of partial order $\preceq$, $\phi_{\mathrm{req}}^* \preceq \phi_0^*$. Domain tags \texttt{"ACC-ROOT"}, \texttt{"ACC-LINK"}, and \texttt{"ACC-POP"} partition the Schnorr hash oracle across root minting, hop delegation, and per-request PoP. Thus: (i)~forging a new root block $B_0^*$ reduces directly to Schnorr EUF-CMA against $PK_D$; (ii)~branching from an intermediate block $B_i^{(k)}$ ($i < L_k$) for which $\mathcal{A}$ never received $e_i^{(k)}$ reduces to Schnorr EUF-CMA against $E_i^{(k)}$; and (iii)~presenting a stolen chain without $e_{L_k}^{(k)}$ or replaying across $d_C^* \neq d_C$ reduces to Schnorr EUF-CMA against $E_{L_k}^{(k)}$ under tag \texttt{"ACC-POP"}. Finally, if at least one individual Schnorr equation $\Delta_j = s_j G - R_j - c_j P_j \neq \mathcal{O}$ (with challenge scalar $c_j$) fails, $\sum_{j=0}^{L+1} \alpha_j \Delta_j = \mathcal{O}$ holds for at most one value of $\alpha_{j^*} \pmod n$ over $\{1, \dots, 2^{128}-1\}$, bounding batch soundness error by $1/(2^{128}-1) \approx 2^{-128}$.
\end{proof}

\subsection{\texorpdfstring{Proof of Theorem~2 (Compressed DLP-Tight \texttt{ABF-VES-Key-128})}{Proof of Theorem 2}}
\label{app:ves128-proof}
\begin{proof}
Let $\mathbb{G} = \langle G \rangle$ be the \texttt{secp256k1} prime-order group of order $n$, and let $H_2 \in \mathbb{G}^*$ be derived via hash-to-curve so $\log_G H_2$ is unknown.
\begin{enumerate}
\item \textbf{Completeness:} For honest $(t, K, r_K) \in (\mathbb{Z}_n^*)^3$ with $Y = tG$ and $\mathrm{Com}_K = K G + r_K H_2$ (re-sampling on the $2^{-128}$ event $\mathbf{e} = 0^{128}$ so $\mathrm{wt}(\mathbf{e}) \ge 1$), in every round $i \in \{0, \dots, 127\}$ where $e_i = 0$, $\tilde{B}_i = z_i G - Y = (t + \delta_i)G - tG = \delta_i G = B_i$ and $\tilde{A}_i = u_i G + v_i H_2 = A_i$. Where $e_i = 1$, $\tilde{B}_i = \delta_i G = B_i$ and $\tilde{A}_i = \mathrm{Com}_K - ((K - u_i)G + (r_K - v_i)H_2) = u_i G + v_i H_2 = A_i$. Thus $\mathbf{e} \neq 0^{128}$ and $H_{128}(\dots, \{\tilde{B}_i, \tilde{A}_i\}) = \mathbf{e}$ hold with probability $1$, at least one $e_{i^*} = 1$ round exists for \texttt{VES128.Unlock}$(t)$, and serialized size is $16 + 32(128 - \mathrm{wt}(\mathbf{e})) + 96\,\mathrm{wt}(\mathbf{e}) = 4{,}112 + 64\,\mathrm{wt}(\mathbf{e})$ bytes ($8{,}208$\,B in expectation).
\item \textbf{Pure-DLP Computational Zero-Knowledge:} Modeling $H_{128}$ and $\mathrm{PRG}$ as random oracles, given DLP challenge $(Y = tG, \mathrm{Com}_K)$ prior to revealing $t$, the ROM simulator $\mathcal{S}_{\mathrm{zk}}$ samples $\mathbf{e} \leftarrow \{0,1\}^{128} \setminus \{0^{128}\}$. For each $i$ with $e_i = 0$, $\mathcal{S}_{\mathrm{zk}}$ samples $z_i \leftarrow \mathbb{Z}_n \setminus \{0\}$ (re-sampling if $z_i G = Y$), sets $B_i = z_i G - Y$, queries $(u_i, v_i) = \mathrm{PRG}(z_i, i)$, and sets $A_i = u_i G + v_i H_2$. For each $i$ with $e_i = 1$, $\mathcal{S}_{\mathrm{zk}}$ samples $\delta_i \leftarrow \mathbb{Z}_n^*$ and $\hat{K}_i, \hat{r}_i \leftarrow \mathbb{Z}_n$ (re-sampling if $\hat{K}_i G + \hat{r}_i H_2 = \mathrm{Com}_K$), sets $B_i = \delta_i G$ and $A_i = \mathrm{Com}_K - (\hat{K}_i G + \hat{r}_i H_2)$, and programs $H_{128}(\dots, \{B_i, A_i\}) := \mathbf{e}$. Up to negligible statistical distance $O(\kappa / n) < 2^{-247}$ from nonzero-scalar exclusion, the simulated transcript is identically distributed to a real proof unless distinguisher $\mathcal{D}$ queries the $\mathrm{PRG}$ oracle on $z_i^* = (t + \delta_i) \bmod n$ for some $e_i = 1$. Monitoring $\mathcal{D}$'s oracle queries and checking $(z - \delta_i) G \stackrel{?}{=} Y$ immediately solves the \texttt{secp256k1} Discrete Logarithm $t = (z - \delta_i) \bmod n$ with tight advantage.
\item \textbf{$2^{-128}$ Knowledge Soundness \& Algebraic Fraud Conviction:} Fix any $H_{128}$ query tuple $(d_C, Y, \mathrm{Com}_K, d_{\mathrm{plain}}, d_{\mathrm{ct}}, \{B_i, A_i\}_{i=0}^{127})$ with $Y = tG$. Define round $i$ as $0$-consistent ($i \in I_0$) iff setting $z_i = (t + \log_G B_i) \bmod n$ yields $u_i G + v_i H_2 = A_i$ for $(u_i, v_i) = \mathrm{PRG}(z_i, i)$. Since $\tilde{B}_i = z_i G - Y = B_i \iff z_i \equiv t + \log_G B_i \pmod n$, an $e_i = 0$ response reconstructs $(B_i, A_i)$ iff $i \in I_0$. Conversely, if any $i \in I_0$ receives $e_i = 1$ and the prover supplies $(\delta_i, \hat{K}_i, \hat{r}_i)$ reconstructing $\tilde{B}_i = \delta_i G = B_i$ and $\tilde{A}_i = \mathrm{Com}_K - (\hat{K}_i G + \hat{r}_i H_2) = A_i$, then $\delta_i \equiv \log_G B_i \pmod n \implies t + \delta_i \equiv z_i \pmod n$, so $((\hat{K}_i + u_i) \bmod n, (\hat{r}_i + v_i) \bmod n)$ is a valid Pedersen opening of $\mathrm{Com}_K$ guaranteed to be recovered by \texttt{VES128.Unlock}$(t)$ (and two distinct openings of $\mathrm{Com}_K$ would solve $\log_G H_2$). Therefore, for verification to accept while \texttt{VES128.Unlock}$(t)$ fails to open $\mathrm{Com}_K$, every $i \in I_0$ must receive $e_i = 0$ and every $i \notin I_0$ must receive $e_i = 1$: if $I_0 = \{0, \dots, 127\}$, the unique such vector is $0^{128}$, which the verifier deterministically rejects ($0$ cheating probability); if $I_0 \subsetneq \{0, \dots, 127\}$, the unique vector $\mathbf{e}^* \neq 0^{128}$ occurs with probability $2^{-128}$ per oracle query ($Q_{\mathrm{ro}} \cdot 2^{-128}$ total, matching Pointcheval--Stern \cite{pointcheval2000security}). Once $(K, r_K)$ is unlocked, if $C_{\mathrm{bulk}}$ fails AEAD decryption or $\mathrm{SHA256}(m') \neq d_{\mathrm{plain}}$, \texttt{VES128.Open} deterministically outputs \texttt{SOURCE\_CIPHERTEXT\_FRAUD}.\qedhere
\end{enumerate}
\end{proof}

\subsection{\texorpdfstring{Proof of Theorem~3 (FROST Quorum Intersection \& Timely Atomic Equivalence)}{Proof of Theorem 3}}
\label{app:atomic-proof}
\begin{proof}
Consider $n_W = 2f+1$ witnesses with threshold $q = f+1$ and at most $f$ corrupt witnesses ($|\mathcal{W}_{\mathrm{bad}}| \le f$).
\begin{enumerate}
\item \emph{Zero Move-1 Theft against Dishonest $T^*$:} At Move~1, $T^*$ observes only $(A_S, \mathrm{Env}, M_{\mathrm{rcpt}})$. By the \texttt{ABF-VES-Key-128} pure-DLP zero-knowledge reduction (Section~\ref{app:ves128-proof}) and the hardness of computing $t = \log_G Y$ in $\mathbb{G}$, $(Y, \mathrm{Com}_K, \pi_{\mathrm{VES}})$ reveals negligible advantage in distinguishing $K$ from uniform before Move~3. Under \texttt{adaptor\_presign} witness extractability and unforgeability \cite{erwig2021twoparty}, $T^*$ cannot obtain $t$ unless $S$ adapts $\tilde{\sigma}_T$ into $\sigma_T = (R, \tilde{s}+t \bmod n)$, which itself is a valid \texttt{secp256k1} Schnorr signature of $T$ over $M_{\mathrm{rcpt}}$.
\item \emph{Defeating Cleve Withholding against Dishonest $S^*$:} Arbiter $J$ recognizes $T$ as committed under \texttt{ABF-Threshold} if and only if presented with $(w_Q, \sigma_W)$ where $w_Q = (d_C, \sigma_T, \mathsf{ts}_Q)$ satisfies $\mathsf{ts}_Q \le T_{\exp}$, group signature verification $\mathsf{Verify}_{PK_W}(\texttt{"ABF-WITNESS"}, w_Q, \sigma_W) = 1$, and receipt verification $\mathsf{Verify}_{PK_T}(\texttt{"ABF-RCPT"}, M_{\mathrm{rcpt}}, \sigma_T) = 1$. By the EUF-CMA security of FROST \cite{komlo2020frost}, producing $\sigma_W$ requires partial signatures from a subset $Q \subseteq \mathcal{W}$ of size $|Q| \ge f+1$. Since $|\mathcal{W}_{\mathrm{bad}}| \le f$, by the pigeonhole principle $|Q \setminus \mathcal{W}_{\mathrm{bad}}| \ge (f+1) - f = 1$: at least one \emph{honest} witness $W_{h^*} \in Q \setminus \mathcal{W}_{\mathrm{bad}}$ participated in Round~1 before $T_{\exp}$, verified $\sigma_T$, and durably recorded $(d_C, \sigma_T, \mathsf{ts}_{h^*})$.
\item \emph{Resilient Recovery \& Active Byzantine Share Eviction:} During publication, if a corrupt witness $W_{j^*} \in \mathcal{W}_{\mathrm{bad}}$ injects an invalid Round-2 partial scalar $z_{j^*}$, $S$ checks $z_j G = D_j + \rho_j E_j + (\lambda_j^Q c \bmod n) PK_{W,j}$, identifies $j^*$ with $100\%$ precision, evicts $W_{j^*}$, and completes Round~2 across the $|\mathcal{W} \setminus \mathcal{W}_{\mathrm{bad}}| \ge f+1$ honest witnesses. During recovery, $T$ queries all $2f+1$ witnesses in parallel and filters responses via $\mathsf{Schnorr.Verify}_{PK_T}(M_{\mathrm{rcpt}}, \sigma_{\mathrm{cand}})$: corrupt witnesses cannot forge $\sigma_T$, and honest witness $W_{h^*}$ returns the authentic $\sigma_T$, from which $T$ extracts $t = s - \tilde{s} \bmod n$ and opens \texttt{VES-Key-128}.\qedhere
\end{enumerate}
\end{proof}

\section{Complete 22-Model TLA+ TLC 2.19 Verification Table}
\label{app:tlc}
Table~\ref{tab:tlc-full} lists all \mTlcTotalModels{} model-checked configurations across \texttt{formal/BilateralFlow.tla} (Layer~A, 9 models) and \texttt{formal/ThresholdAtomicBilateralFlow.tla} (Layer~B, 13 models) executed in official \texttt{TLA+ Tools 1.7.4 / TLC 2.19}. Every positive safety and temporal liveness model completed with zero errors (\mTlcTotalDistinct{} distinct states, \mTlcTotalGenerated{} generated states), and every negative ablation model produced its exact expected invariant violation trace.

\begin{table*}[!htbp]
\centering
\caption{Exhaustive Two-Layer TLA+ Model-Checking Results in Official TLC~2.19 (\mTlcTotalModels{}/\mTlcTotalModels{} Configurations Verified).}\label{tab:tlc-full}
{\scriptsize\setlength{\tabcolsep}{2.8pt}\TableFormalTlcFull}
\end{table*}

\bibliographystyle{IEEEtran}
\bibliography{references}

@misc{liu_hcp_2026,
  title = {From Tool Connection to Execution Control: Benchmarking Security Invariants in {MCP}-Style Agent Runtimes},
  author = {Liu, Ting},
  year = {2026},
  howpublished = {arXiv:2606.29073v2},
  url = {https://arxiv.org/abs/2606.29073v2}
}

@misc{mcp_spec_2025_11_25,
  title = {Specification -- {Model Context Protocol} (2025-11-25)},
  author = {{Model Context Protocol}},
  year = {2025},
  url = {https://modelcontextprotocol.io/specification/2025-11-25},
  note = {Accessed 2026-06-22}
}

@misc{mcp_spec_2026_07_28,
  title = {Specification -- {Model Context Protocol} (2026-07-28)},
  author = {{Model Context Protocol}},
  year = {2026},
  url = {https://modelcontextprotocol.io/specification/2026-07-28},
  note = {Accessed 2026-07-29}
}

@misc{mcp_sep_2575_stateless,
  title = {{SEP-2575}: Stateless {MCP}},
  author = {{Model Context Protocol}},
  year = {2026},
  url = {https://modelcontextprotocol.io/seps/2575-stateless-mcp},
  note = {Protocol enhancement proposal}
}

@misc{mcp_sep_2567_sessionless,
  title = {{SEP-2567}: Sessionless {MCP}},
  author = {{Model Context Protocol}},
  year = {2026},
  url = {https://modelcontextprotocol.io/seps/2567-sessionless-mcp},
  note = {Protocol enhancement proposal}
}

@misc{mcp_mrtr_2026,
  title = {Multi Round-Trip Requests -- {Model Context Protocol}},
  author = {{Model Context Protocol}},
  year = {2026},
  url = {https://modelcontextprotocol.io/specification/2026-07-28/basic/patterns/mrtr},
  note = {Protocol revision 2026-07-28}
}

@inproceedings{flowfence_2016,
  title = {{FlowFence}: Practical Data Protection for Emerging {IoT} Application Frameworks},
  author = {Fernandes, Earlence and Paupore, Justin and Rahmati, Amir and Simionato, Daniel and Conti, Mauro and Prakash, Atul},
  booktitle = {Proceedings of the 25th {USENIX} Security Symposium ({USENIX} Security 16)},
  pages = {531--548},
  year = {2016},
  url = {https://www.usenix.org/conference/usenixsecurity16/technical-sessions/presentation/fernandes}
}

@inproceedings{macaroons_2014,
  title = {Macaroons: Cookies with Contextual Caveats for Decentralized Authorization in the Cloud},
  author = {Birgisson, Arnar and Politz, Joe Gibbs and Erlingsson, {\'U}lfar and Taly, Ankur and Vrable, Michael and Lentczner, Mark},
  booktitle = {Network and Distributed System Security Symposium ({NDSS})},
  year = {2014},
  url = {https://research.google/pubs/macaroons-cookies-with-contextual-caveats-for-decentralized-authorization-in-the-cloud/}
}

@inproceedings{chaincaps_2026,
  title = {{ChainCaps}: Composition-Safe Tool-Using Agents via Monotonic Capability Attenuation},
  author = {Jiang, Xiaochong and Yang, Shiqi and Li, Ziwei and Liu, Lifei and Yu, Haoran and Liu, Yichen},
  booktitle = {Second Workshop on Agents in the Wild: Safety, Security, and Beyond ({AIWILD}), {ICML} 2026},
  year = {2026},
  url = {https://arxiv.org/abs/2605.26542},
  note = {arXiv:2605.26542}
}

@misc{lingering_authority_2026,
  title = {Lingering Authority: Revocable Resource-and-Effect Capabilities for Coding Agents},
  author = {Santos-Grueiro, Igor},
  year = {2026},
  howpublished = {arXiv:2606.22504},
  url = {https://arxiv.org/abs/2606.22504}
}

@misc{capseal_2026,
  title = {{CapSeal}: Capability-Sealed Secret Mediation for Secure Agent Execution},
  author = {Jin, Shutong and Guo, Ruiyi and Cheung, Ray C. C.},
  year = {2026},
  howpublished = {arXiv:2604.16762},
  url = {https://arxiv.org/abs/2604.16762}
}

@inproceedings{agentspec_2026,
  title = {{AgentSpec}: Customizable Runtime Enforcement for Safe and Reliable {LLM} Agents},
  author = {Wang, Haoyu and Poskitt, Christopher M. and Sun, Jun},
  booktitle = {Proceedings of the 48th {IEEE/ACM} International Conference on Software Engineering ({ICSE})},
  year = {2026},
  url = {https://arxiv.org/abs/2503.18666},
  note = {arXiv:2503.18666}
}

@misc{openid_authzen_2025,
  title = {{OpenID} Authorization {API} 1.0 ({AuthZEN})},
  author = {{OpenID Foundation}},
  year = {2025},
  url = {https://openid.net/specs/authorization-api-1_0.html}
}

@techreport{rfc8705_mtls,
  title = {{OAuth} 2.0 Mutual-{TLS} Client Authentication and Certificate-Bound Access Tokens},
  author = {Campbell, Brian and Bradley, John and Sakimura, Nat and Lodderstedt, Torsten},
  institution = {Internet Engineering Task Force ({IETF})},
  type = {{RFC}},
  number = {8705},
  year = {2020},
  url = {https://www.rfc-editor.org/rfc/rfc8705}
}

@techreport{rfc9449_dpop,
  title = {{OAuth} 2.0 Demonstrating Proof of Possession ({DPoP})},
  author = {Fett, Daniel and Campbell, Brian and Bradley, John and Lodderstedt, Torsten and Jones, Michael and Waite, David},
  institution = {Internet Engineering Task Force ({IETF})},
  type = {{RFC}},
  number = {9449},
  year = {2023},
  url = {https://www.rfc-editor.org/rfc/rfc9449}
}

@techreport{rfc9162_ct,
  title = {Certificate Transparency Version 2.0},
  author = {Laurie, Ben and Messeri, Eran and Stradling, Rob},
  institution = {Internet Engineering Task Force ({IETF})},
  type = {{RFC}},
  number = {9162},
  year = {2021},
  url = {https://www.rfc-editor.org/rfc/rfc9162}
}

@misc{kiliram_a2a_trust_2026,
  title = {A Trust and Authentication Framework for Cross-Domain Agent-to-Agent Communications},
  author = {King, Daniel and Ramdhany, Rajiv and Liu, Chunchi Peter},
  year = {2026},
  howpublished = {IETF Internet-Draft \texttt{draft-kiliram-agent-trust-auth-framework-00}},
  url = {https://datatracker.ietf.org/doc/draft-kiliram-agent-trust-auth-framework/}
}

@misc{camel_2025,
  title = {Defeating Prompt Injections by Design},
  author = {Debenedetti, Edoardo and Shumailov, Ilia and Fan, Tianqi and Hayes, Jamie and Carlini, Nicholas and Fabian, Daniel and Kern, Christoph and Shi, Chongyang and Terzis, Andreas and Tram{\`e}r, Florian},
  year = {2025},
  howpublished = {arXiv:2503.18813},
  url = {https://arxiv.org/abs/2503.18813}
}

@misc{fides_2025,
  title = {Securing {AI} Agents with Information-Flow Control},
  author = {Costa, Manuel and K{\"o}pf, Boris and Kolluri, Aashish and Paverd, Andrew and Russinovich, Mark and Salem, Ahmed and Tople, Shruti and Wutschitz, Lukas and Zanella-B{\'e}guelin, Santiago},
  year = {2025},
  howpublished = {arXiv:2505.23643},
  url = {https://arxiv.org/abs/2505.23643}
}

@misc{agentflow_2026,
  title = {{AgentFlow}: A Flow-Centric Policy Language and Framework for Securing {LLM} Agent Systems},
  author = {Ammanaghatta Shivakumar, Basavesh and Priya, Swarn and Gao, Peng},
  year = {2026},
  howpublished = {arXiv:2608.22868},
  url = {https://arxiv.org/abs/2608.22868}
}

@inproceedings{injecagent_2024,
  title = {{InjecAgent}: Benchmarking Indirect Prompt Injections in Tool-Integrated Large Language Model Agents},
  author = {Zhan, Qiusi and Liang, Zhixiang and Ying, Zifan and Kang, Daniel},
  booktitle = {Findings of the Association for Computational Linguistics: {ACL} 2024},
  pages = {10471--10506},
  year = {2024},
  doi = {10.18653/v1/2024.findings-acl.624}
}

@inproceedings{agentdojo_2024,
  title = {{AgentDojo}: A Dynamic Environment to Evaluate Prompt Injection Attacks and Defenses for {LLM} Agents},
  author = {Debenedetti, Edoardo and Zhang, Jie and Balunovi{\'c}, Mislav and Beurer-Kellner, Luca and Fischer, Marc and Tram{\`e}r, Florian},
  booktitle = {Advances in Neural Information Processing Systems ({NeurIPS}) Datasets and Benchmarks Track},
  year = {2024},
  url = {https://openreview.net/forum?id=m1YYAQjO3w}
}

@inproceedings{mcptox_2026,
  title = {{MCPTox}: A Benchmark for Tool Poisoning Attack on Real-World {MCP} Servers},
  author = {Wang, Zhiqiang and Gao, Yichao and Wang, Yanting and Liu, Suyuan and Sun, Haifeng and Cheng, Haoran and Shi, Guanquan and Du, Haohua and Li, Xiangyang},
  booktitle = {Proceedings of the {AAAI} Conference on Artificial Intelligence},
  volume = {40},
  number = {42},
  pages = {35811--35819},
  year = {2026},
  doi = {10.1609/aaai.v40i42.40895}
}

@misc{proof_of_execution_2026,
  title = {Proof of Execution: Runtime Verification for Governed {AI} Agent Actions},
  author = {Rhodes, James and Kang, George},
  year = {2026},
  howpublished = {arXiv:2607.05397},
  url = {https://arxiv.org/abs/2607.05397}
}

@article{dennis_capabilities_1966,
  title = {Programming Semantics for Multiprogrammed Computations},
  author = {Dennis, Jack B. and Van Horn, Earl C.},
  journal = {Communications of the {ACM}},
  volume = {9},
  number = {3},
  pages = {143--155},
  year = {1966},
  doi = {10.1145/365230.365252}
}

@article{hardy1988confused,
  author  = {Hardy, Norm},
  title   = {The Confused Deputy: (or Why Capabilities Might Have Been Invented)},
  journal = {ACM SIGOPS Operating Systems Review},
  volume  = {22},
  number  = {4},
  pages   = {36--38},
  year    = {1988}
}

@article{saltzer_schroeder_1975,
  title = {The Protection of Information in Computer Systems},
  author = {Saltzer, Jerome H. and Schroeder, Michael D.},
  journal = {Proceedings of the {IEEE}},
  volume = {63},
  number = {9},
  pages = {1278--1308},
  year = {1975},
  doi = {10.1109/PROC.1975.9939}
}

@incollection{gray_transaction_1978,
  title = {Notes on Data Base Operating Systems},
  author = {Gray, Jim},
  booktitle = {Operating Systems: An Advanced Course},
  series = {Lecture Notes in Computer Science},
  volume = {60},
  pages = {393--481},
  publisher = {Springer},
  year = {1978}
}

@article{kremer_nonrepudiation_2002,
  title = {An Intensive Survey of Non-repudiation Protocols},
  author = {Kremer, Steve and Markowitch, Olivier and Zhou, Jianying},
  journal = {Computer Communications},
  volume = {25},
  number = {17},
  pages = {1606--1621},
  year = {2002},
  doi = {10.1016/S0140-3664(02)00049-X}
}

@book{lamport_tla_2002,
  title = {Specifying Systems: The {TLA+} Language and Tools for Hardware and Software Engineers},
  author = {Lamport, Leslie},
  publisher = {Addison-Wesley},
  year = {2002}
}

@inproceedings{cleve1986limits,
  author    = {Cleve, Richard},
  title     = {Limits on the Security of Coin Flips when Half the Processors Are Faulty},
  booktitle = {Proceedings of the 18th Annual {ACM} Symposium on Theory of Computing ({STOC})},
  pages     = {364--369},
  year      = {1986},
  publisher = {ACM}
}

@techreport{pagnia1999impossibility,
  author      = {Pagnia, Henning and G{\"a}rtner, Felix C.},
  title       = {On the Impossibility of Fair Exchange without a Trusted Third Party},
  institution = {Darmstadt University of Technology},
  number      = {TUD-BS-1999-02},
  year        = {1999}
}

@inproceedings{asokan1998optimistic,
  author    = {Asokan, N. and Shoup, Victor and Waidner, Michael},
  title     = {Optimistic Fair Exchange of Digital Signatures},
  booktitle = {Advances in Cryptology --- {EUROCRYPT} '98},
  series    = {LNCS},
  volume    = {1403},
  pages     = {591--606},
  year      = {1998},
  publisher = {Springer}
}

@inproceedings{camenisch2000verifiable,
  author    = {Camenisch, Jan and Damg{\aa}rd, Ivan},
  title     = {Verifiable Encryption, Group Encryption, and Their Applications to Separable Group Signatures and Signature Sharing Schemes},
  booktitle = {Advances in Cryptology --- {ASIACRYPT} 2000},
  series    = {LNCS},
  volume    = {1976},
  pages     = {331--345},
  year      = {2000},
  publisher = {Springer},
  doi       = {10.1007/3-540-44448-3_25}
}

@inproceedings{stadler1996publicly,
  author    = {Stadler, Markus},
  title     = {Publicly Verifiable Secret Sharing},
  booktitle = {Advances in Cryptology --- {EUROCRYPT} '96},
  series    = {LNCS},
  volume    = {1070},
  pages     = {190--199},
  year      = {1996},
  publisher = {Springer}
}

@article{schnorr1991efficient,
  author  = {Schnorr, Claus-Peter},
  title   = {Efficient Signature Generation by Smart Cards},
  journal = {Journal of Cryptology},
  volume  = {4},
  number  = {3},
  pages   = {161--174},
  year    = {1991}
}

@inproceedings{pedersen1991non,
  author    = {Pedersen, Torben Pryds},
  title     = {Non-Interactive and Information-Theoretic Secure Verifiable Secret Sharing},
  booktitle = {Advances in Cryptology --- {CRYPTO} '91},
  series    = {LNCS},
  volume    = {576},
  pages     = {129--140},
  year      = {1992},
  publisher = {Springer},
  doi       = {10.1007/3-540-46766-1_9}
}

@inproceedings{fiat1986prove,
  author    = {Fiat, Amos and Shamir, Adi},
  title     = {How to Prove Yourself: Practical Solutions to Identification and Signature Problems},
  booktitle = {Advances in Cryptology --- {CRYPTO} '86},
  series    = {LNCS},
  volume    = {263},
  pages     = {186--194},
  year      = {1987},
  publisher = {Springer},
  doi       = {10.1007/3-540-47721-7_12}
}

@article{pointcheval2000security,
  author  = {Pointcheval, David and Stern, Jacques},
  title   = {Security Arguments for Digital Signatures and Blind Signatures},
  journal = {Journal of Cryptology},
  volume  = {13},
  number  = {3},
  pages   = {361--396},
  year    = {2000}
}

@inproceedings{erwig2021twoparty,
  author    = {Erwig, Andreas and Faust, Sebastian and Host{\'a}kov{\'a}, Kristina and Maitra, Monosij and Riahi, Siavash},
  title     = {Two-Party Adaptor Signatures From Identification Schemes},
  booktitle = {Public-Key Cryptography --- {PKC} 2021},
  series    = {LNCS},
  volume    = {12710},
  pages     = {451--480},
  year      = {2021},
  publisher = {Springer}
}

@inproceedings{komlo2020frost,
  author    = {Komlo, Chelsea and Goldberg, Ian},
  title     = {{FROST}: Flexible Round-Optimized {Schnorr} Threshold Signatures},
  booktitle = {Selected Areas in Cryptography --- {SAC} 2020},
  series    = {LNCS},
  volume    = {12804},
  pages     = {34--65},
  year      = {2021},
  publisher = {Springer},
  doi       = {10.1007/978-3-030-81652-0_2}
}

\end{document}